\documentclass[conference,compsoc]{IEEEtran}
\IEEEoverridecommandlockouts

\usepackage{tikz}
\usepackage{amsmath}
\usepackage{enumitem}
\usepackage{color, soul}
\usepackage{xspace}
\usepackage{booktabs}
\usepackage{makecell}
\usepackage{multirow}
\usepackage{tabularx}
\usepackage{makecell}
\usepackage[table]{xcolor}
\usepackage{subcaption}

\newcommand{\qquote}[2]{{\textit{``#2'’}}}

\renewcommand{\paragraph}[1]{\vspace{2pt}\noindent\textbf{#1.}\quad}
\newcommand{\paranoperiod}[1]{\vspace{2pt}\noindent\textbf{#1}\quad}

\makeatletter
\newcommand{\subsubsectionnoperiod}[1]{%
    \subsubsection[#1]{%
        #1%
        \begingroup
        \def\@IEEEsectpunct{\endgroup\space}%
    }%
}
\makeatother

\usepackage{url}

\setlist[itemize]{noitemsep, topsep=0pt}
\setlist[enumerate]{noitemsep, topsep=0pt}

\usepackage{tikz}
\newcommand*\emptycirc[1][1ex]{\tikz\draw (0,0) circle (#1);}
\newcommand*\halfcirc[1][1ex]{
  \begin{tikzpicture}
  \draw[fill] (0,0)-- (90:#1) arc (90:270:#1) -- cycle ;
  \draw (0,0) circle (#1);
  \end{tikzpicture}}
\newcommand*\fullcirc[1][1ex]{\tikz\fill (0,0) circle (#1);}

\newcommand*\rot{\rotatebox[origin=l]{90}}

\begin{document}

\title{Beg to DFIR: How Little We Know About the Causes of Security Incidents}


\author{\IEEEauthorblockN{Kimberly Ruth}
\IEEEauthorblockA{University of Chicago\IEEEauthorrefmark{1}\\
kcruth@uchicago.edu}
\and
\IEEEauthorblockN{Raymond Buernor Obu}
\IEEEauthorblockA{Stanford University\\
oburay@stanford.edu}
\and
\IEEEauthorblockN{Karena Gau}
\IEEEauthorblockA{Stanford University\\
kgau@stanford.edu}
\and
\IEEEauthorblockN{Tara Dixit}
\IEEEauthorblockA{Stanford University\\
tdixit@stanford.edu}
\and
\IEEEauthorblockN{Zakir Durumeric}
\IEEEauthorblockA{Stanford University\\
zakir@cs.stanford.edu}
\thanks{\IEEEauthorrefmark{1} Work done while at Stanford University.}}

\maketitle

\begin{abstract}

Understanding patterns across organizational security incidents is critical to informing defenses. In this work, we investigate what the cybersecurity community understands about incidents through published data and reports from Digital Forensics and Incident Response (DFIR) firms and cyberinsurance providers---organizations with the best visibility given their role in responding to incidents at scale.
We find that there is little consensus on how incidents occur in practice, for even the most basic questions like most common initial access vectors and exploited vulnerabilities.  Unfortunately, diagnosing the significant differences across providers is prohibitively difficult not only due to inherent differences in vantage point, but also due to inconsistencies in what and how data is presented.
We conclude that the community must rethink how incident data is collected, shared, and analyzed if we are to understand how incidents are occurring and better protect against them.

\end{abstract}

\section{Introduction}

Organizations face a diverse and continually evolving set of cybersecurity threats ranging from cloud service misconfigurations to rogue employees~\cite{cisa-advisories, voice-of-ciso}. Working within business and resource constraints, security leaders must carefully prioritize investments and select from a litany of proposed solutions~\cite{moore_identifying_2016, kcr2024ciso}.
Effective prioritization requires understanding how adversaries compromise organizations and what defenses are most effective at protecting against them---insight best understood from prior incidents.

However, reliable incident data is difficult to come by. Due to liability concerns~\cite{woods2023lessons}, organizations rarely publicly detail security breach mechanisms and in-place security controls. Breach disclosure laws only apply in limited circumstances and jurisdictions (e.g.,~\cite{hhs-breach-db, ca-breach-db}), and when disclosures occur, they typically describe the scope and impact of a breach rather than its causes. Deeper details may emerge through court cases, but only a small fraction of breaches lead to litigation~\cite{perkins2023spreading}, biased toward high-profile cases.

Without alternative sources of large-scale data, the security industry relies on reporting from Digital Forensics and Incident Response (DFIR) contractors and cyberinsurance providers. 
By directly working with clients in the aftermath of an incident, these firms analyze thousands of incidents per year, have deep visibility into breaches, and thereby have the best vantage point to study attacker behavior and incident causes.
For this reason, these firms' published findings have become the foundation not only for security leaders prioritizing interventions, but also for actuaries setting insurance premiums~\cite{actuary-data}, governments designing nationwide programs~\cite{cidawg}, and recently, some academic researchers studying defense efficacy~\cite{woods2023evidence}. Indeed, despite access to federal reporting data, U.S.~Congress instead mandated that CISA use this industry data to \qquote{CIRCIA}{assess the effectiveness of security controls ... [and] potential impact of cyber incidents} for critical infrastructure sectors~\cite{circia}.

Despite their importance to many decision-makers, these firms' findings have not received rigorous validation. Anecdotally, some industry observers have noted that valuable empirical insights are buried among marketing materials, mixed with expert polls, and muddied by analysis of inconsistent quality~\cite{linkedin-rumblings-1, linkedin-rumblings-2, woods2023evidence}---inspiring calls for improved data and information-sharing in the industry~\cite{cyberuk-panel, woods2023evidence}. To date, though, ad hoc observations and intuitive uneasiness have not spurred ecosystem-wide improvements.

In this work, we systematically study how much our industry understands about what leads to security incidents. Through a mixed-methods comparative analysis of 31 reports across a 3-year period, we assess our community's ability to answer basic quantitative questions about the incident landscape, such as what the leading cause of incidents is today, whether different industry sectors face different top threats, and how incident patterns are evolving over time as defenders and adversaries do (e.g., adopting advanced AI capabilities). Specifically, we ask:

\begin{enumerate}[label={\bfseries RQ\arabic*:},leftmargin=1cm, topsep=-2pt,itemsep=0pt,partopsep=1ex,parsep=1ex]
    \item What does the community understand about how incidents commonly occur?
    \item Where are there important gaps in the community’s knowledge?
    \item What is required to build a stronger scientific understanding of incidents?
\end{enumerate}

\noindent Despite the promise of these firms' privileged perspective, we find that building a reliable understanding from them is nearly impossible. Firms show at best moderate agreement about who is targeted and how attackers gain a foothold. Even for the basic fact of what initial access vector (IAV) most commonly precipitates a major incident, there is no majority consensus. Estimates of IAV frequency vary by tens of percentage points: at the extreme, estimates of incidents attributable to externally exposed services range from less than 2\% to greater than 50\%. There is no CVE universally agreed upon as being one of the most commonly exploited CVEs. In select cases, we observe self-contradictory reports.

We identify systemic reasons for the community's lack of collective understanding.
Wide-ranging choices in how results are reported stymie analysis, and missing methodological details make it prohibitively difficult to diagnose why sources come to different conclusions.
Most sources do not even use consistent categories to describe initial access, complicating direct comparison.
Industry-sector and temporal breakdowns fail due to data sparsity and noise.
While some variance may be explained by sources' differing vantage points, we lack the ability to quantify and correct for this factor. 
These barriers to understanding, interpreting, and comparing results across sources limit the credible conclusions we can draw about how incidents occur.

These discrepancies call into question the reliability of the industry's understanding of incidents today.
We lack a ground truth to assess how well individual perspectives capture the broader incident landscape, but they cannot all be correct.
With no strong alternative data to turn to, it is imperative that the security community address this problem.
We call upon the industry to establish a better common language for incidents, increase transparency about data composition and methodology, and coordinate and aggregate results across the industry.
By doing so, there is hope for these sources to grow into their potential as a truly invaluable inside perspective on what causes incidents.

\section{Background and Related Work}

Both DFIR firms and cyberinsurers assist organizations with handling major cybersecurity incidents. During an incident, a DFIR is contracted short-term for technical diagnosis, containment, and remediation expertise~\cite{dfir-def}. Mature organizations often have a DFIR on retainer, and (less commonly) bring in multiple DFIR firms during complex incidents~\cite{dfir-multiple}. In addition to covering agreed-upon costs of an incident, which may include ransom payments, business interruption losses, fines, and customer notification costs~\cite{tsohou2023cyber}, cyberinsurers sometimes provide proactive monitoring services and refer clients to specific DFIR partners~\cite{talesh2018data}. 
Decision-makers across the public and private sectors rely on commercial data sources because no alternative is as comprehensive and wide-ranging. Notably, governments do not have such deep visibility into most incidents; U.S.~CISA's CIDAWG initiative, for instance, exists to engage commercial stakeholders due to lack of equivalent governmental data~\cite{cidawg}.

Nevertheless, commercial incident data has received surprisingly little academic attention.
Prior academic work evaluating security interventions has largely relied on coarse-grained and geographically limited surveys or mandated reporting~\cite{gandal2023empirically, adams2025informative, dinkova2024should}, analyzed high-profile incidents in the public record~\cite{niels-securityinvariants}, conducted isolated experiments~\cite{ho2025understanding, shen2024decoding}, or used expert polls instead (e.g.,~\cite{doss2026development}).
The exception is Woods et~al.~\cite{woods2023evidence}, which uses a mix of industry and academic references to conclude that attack surface management and patch cadence consistently fare best in evaluations; 
however, the study does not explore the incident report ecosystem beyond a convenience sample, deeming it \qquote{woods2023evidence}{unfeasible given that [reports] predominantly consist of marketing material and are rarely organised into journals.} Our work addresses precisely this needle-in-a-haystack problem.

Other studies have worked to quantify the security risk to an organization without measuring adversaries or incident causes directly. A decade of work has used externally measurable vulnerability signals to estimate the likelihood of a company being breached (e.g.,~\cite{liu2015cloudy, sarabi2025scoring}).
Security risk quantification frameworks such as FAIR~\cite{fair}, designed for an organization's internal use, do not have likelihood data built in.
Woods et~al.~\cite{woods2021sok} survey cyber risk quantification methods and introduce a causal model to explain evidence about security intervention effectiveness.

Additionally, some work has critiqued frameworks and datasets often used to measure security risk and efficacy.
Virkud et~al.~\cite{virkud2024does} describe limitations of the MITRE ATT\&CK framework for describing endpoint detection capabilities: many techniques are not actionable for endpoint software makers, and even for those that are, vendors often apply labels inconsistently.
Sun et~al.~\cite{sun2023aspect} find discrepancies among vulnerability databases about vulnerability metadata.

Outside of incident data, the closest prior work has measured the inconsistencies between threat intelligence feeds, showing that sources highlight largely non-overlapping indicators of compromise~\cite{li2019reading, bouwman2020different, ethembabaoglu2026apt}.
Empirical studies have tracked adversary behavior, and identified associated methodological challenges, for particular tactics such as network scanning~\cite{vetterl2018bitter, izhikevich2023cloud} and phishing~\cite{oest2020sunrise, oest2020phishtime}. 
Ruth et~al.~\cite{ruth2025first} study how governments globally advise companies on security.
Using 10-K regulatory filings, Adams et~al.~\cite{adams2025informative} study how firms discuss security around an incident, 
and Hielscher et~al.~\cite{hielscher2025quantifying} form a lower-bound estimate of companies' security implementation.
Our work is complementary, leveraging DFIR and cyberinsurance data.

\section{Methodology}
\label{sec:methods}
\label{sec:codebook}

To analyze the top causes of incidents, we synthesize data from DFIR and cyberinsurance providers' reports.
Our methodology parallels prior work studying ``gray literature'' (material not published through traditional channels)~\cite{ruth2025first}.

\paragraph{Companies in scope}
We used three types of sources:
\begin{itemize}
    \item Firms providing digital forensics and incident response (DFIR) services, such as Crowdstrike and Mandiant. 
    \item Cyberinsurance carriers, brokers, underwriters, and re-insurers (which we collectively describe as cyberinsurers), such as Coalition and Munich Re. 
    \item High-profile aggregated reports: Verizon's Data Breach Investigations Report (DBIR), Cyentia's Information Risk Insights Study (IRIS), and NetDiligence's Cyber Claims Study.
\end{itemize}

\noindent We identified firms of these types using a set of complementary lists of firms: DFIR market assessment reports from Gartner~\cite{gartner} and Forrester~\cite{forrester}; members of NetDiligence's Ransomware Advisory Board~\cite{netdil-board}; founding members of the Cybersecurity Insurance and Data Analysis Working Group (CIDAWG)~\cite{cidawg}; and our own domain knowledge of high-profile aggregators. In total, we identified 66 DFIR firms, 24 cyberinsurers, and 3 aggregators.

\noindent \textit{Limitations.} We take a best-effort approach to identifying sources; while we are confident that we surface major players, we cannot guarantee that our list is comprehensive. Our list is biased toward U.S. companies, as that is where the above forums and market assessors are based, although many of these players also operate internationally.

\paragraph{Building a corpus of reports}
Next, we collected threat landscape reports from the companies in scope. We conducted our search in June 2025. For each company, we visited their website and looked for document repositories (indicated by page titles such as ``Resources,'' ``Insights,'' or ``Blog''), from which we identified all written reports within the past 3 years (2023-2025). 

Outside of aggregators, we only included reports based on first-party incident data. We excluded surveys of practitioners' top concerns; anecdotal case studies of incidents; short updates aggregating data from at most half a year; predictions; reports on specific industry sectors, specific ransomware actors, or specific geographic regions; and pen testing reports without in-the-wild attacker behavior.
We only included reports that included any aggregated quantitative results about incident types, initial access vectors, and/or CVEs. Notably, we excluded forensic reports about isolated incidents and small clusters of adversary activity (e.g.,~\cite{dfirreport}): although they can provide value to mature threat hunting and detection teams, they aim to describe novel and newsworthy tactics rather than the most common ones to prevent.
These inclusion criteria capture first-party data about a broad set of in-the-wild incidents, excluding speculation and small-scale observations.
If we found a relevant report from a prior year, we ran a Google search for the report's name to check for more recent years' editions.
The first and last author conducted the search, conferring as needed; spot checks did not raise quality concerns.

Despite a profusion of documents, quantitative reporting was spotty. Of the 93 companies searched, 60 had some form of published reports, and 25 had reports that met our scoping criteria (Appendix Table~\ref{tab:appendix-reports}); report availability was higher for DFIR firms than for carriers (28\% vs. 16\%).
In total, this search yielded 53 reports, including 21 based on data from 2024 (Appendix Table~\ref{tab:reports}) which we use for the bulk of analysis in this paper.\footnote{Reports based on 2024 data were typically published midway through 2025. At time of analysis, this was the most recent year for which all companies' annual reports were already available.} Of the remaining 32 reports, 
10 (from 5 companies) belong to a series of annual reports which we can use with their 2024 counterparts to study 3-year temporal trends (Section~\ref{sec:longitudinal}).
As sources unpredictably vary their report-writing frequency and sometimes make older reports unavailable, this is our best longitudinal comparison.

\paragraph{Analysis}
Four researchers extracted the reports' content into a structured dataset; each report was assigned one researcher for initial extraction and one for a quality check. 
The structured dataset captures reports' descriptions of their data and methods, such as the industry sectors represented (Section~\ref{sec:scoping}); aggregate quantification of adversary behaviors, such as IAVs and CVEs used (Sections~\ref{sec:iavs} and~\ref{sec:not-iav}); and recommended defenses (Section~\ref{sec:mitigations}). Quality checking involved re-reading the report and comparing to the initial extraction. Workload was distributed by researcher availability. For consistency, the first author conducted either extraction or quality-checking for every report.

We then conducted a mixed-methods analysis on this dataset: wherever possible, we analyzed comparable statistics quantitatively across reports, and where reports' approaches diverged, we used qualitative methods to enable comparison, as detailed below.

\noindent \textit{Harmonizing IAV Language.} Reports describe IAVs using substantially differing schemas---too varied to unify using an existing framework such as MITRE ATT\&CK (Section~\ref{sec:schemarant}). To make comparison possible despite categorical inconsistencies, we form a more flexible unified schema using qualitative coding on the IAV descriptors in the data. 
Three researchers together formed a codebook: we used open coding to group conceptually overlapping descriptors (such as ``stolen credentials'' and ``credential abuse''), and axial coding to categorize codes along complementary dimensions (see Section~\ref{sec:schemarant}). 
Then, two researchers applied the codes to the descriptors in each report: for two reports, they coded the same data independently and observed near-perfect agreement in their results,\footnote{The main disagreement was in how the ``other'' vs. ``unknown'' codes should be used, which was resolved via discussion. Fleiss' kappa $=0.84$ without these cases, and $0.62$ overall, indicating strong agreement.~\cite{landis1977measurement}} then they solo-coded the remaining reports.
Our codebook is included in Appendix~\ref{app:iav-codebook}.

\noindent \textit{Mapping Mitigations to Tactics.}
We qualitatively analyze the defenses recommended for observed attacks. Rather than simply tallying defenses, we connect each defense to the adversary tactic(s)/technique(s) it is intended to mitigate. We use the original text where possible, and we leverage MITRE's knowledge base to infer connections where needed (e.g., the common wisdom that MFA prevents phishing); details are given in Appendix~\ref{app:mitigations}.
Finally, for each adversary technique, one researcher applied inductive in-vivo coding to the associated text about recommended defenses.

\section{Reports' Data Composition}
\label{sec:scoping}

We first investigate what reports disclose about the composition of the data they use for their analysis: the population of organizations covered, the time interval included, and the type of data and incidents analyzed.

Reports disclose data composition factors inconsistently (Appendix Table~\ref{tab:reports}). Nearly half (10/21) do not specify date ranges more granularly than the year; most of those that do specify are offset from the calendar year by more than a month, introducing a temporal confound. Sample sizes are rarely specified (3/21) and only sometimes hinted at with descriptions like \qquote{CyberCX}{hundreds of cyber intrusions} (CyberCX). Despite many sources operating globally, only a minority (8/21) provide any information about their data's geographic biases---and where provided, geographic breakdowns differ in granularity, from continent-scale to individual countries.

While varied data composition is expected from sources' differing vantage points, it does confound downstream analysis. We highlight two confounds in particular: the scope and definition of incidents in the analysis, and the population of affected companies across industry sectors.

\subsection{Incident types}
\label{sec:incident-types}

Reports are not always clear about what kinds of incidents their data is composed of---for instance, whether incidents include attempted attacks thwarted early, or only full-fledged ransomware or data loss.
Indeed, only 13/21 reports (62\%) include any breakdown of the types of incidents analyzed. 
The most common types are BEC and fraud (10), ransomware and extortion (9), network intrusions caught before damage (7), and DoS (4). 
IBM has no overall breakdown, but does include numbers for extortion vs. data theft in manufacturing, implying it tracks at least those two.

Where numerical breakdowns exist, they clearly show data composition differences between sources.
Reported percentages of ransomware incidents range from 15\% (Palo Alto Networks) to 53\% (Check Point);
and financial fraud ranges from less than 1\% (IRIS) to 32\% (At-Bay).
These differences are likely due to report writers' incident response strengths and customer bases, and are not inherently bad: in principle, knowing what proportion of sources' data is BEC vs.\ ransomware could enable correcting for that confound. 

However, reports are not consistent in how they define 
incident types. For instance, four reports group ransomware and non-ransomware extortion into a single reported number, three disclose the percentage of ransomware incidents only, two (Palo Alto Networks and Sophos) provide both numbers separately, and only one (Mandiant) precisely describes \qquote{Mandiant}{multifaceted extortion} with both encryption and data theft components in addition to each type individually. IRIS also encompasses destructive attacks that aim to \qquote{IRIS}{completely eradicate data/systems without the pretense of collecting payment}. Mandiant and IRIS define based on the adversary's \textit{intent} to ransom the organization; At-Bay defines by the actual \textit{outcome} of extortion.
Given these inconsistencies, it is worrisome that only 5 reports provide any explicit definitions of the incident types they measure.

In addition, many reports mix together the aforementioned incident \textit{impacts} with other characteristics, such as malware or insider threat, which are not mutually exclusive. 
For instance, an incident where a malicious insider exfiltrates data would straddle two incident categories. 
Without tiebreak rules or double-labeled incidents, these category overlaps make interpretation blurrier.
We return to the problem of separating attack features in Section~\ref{sec:schemarant}.

\subsection{Population of companies}
\label{sec:sectors}

\begin{figure}
    \centering
    \includegraphics[width=0.9\linewidth]{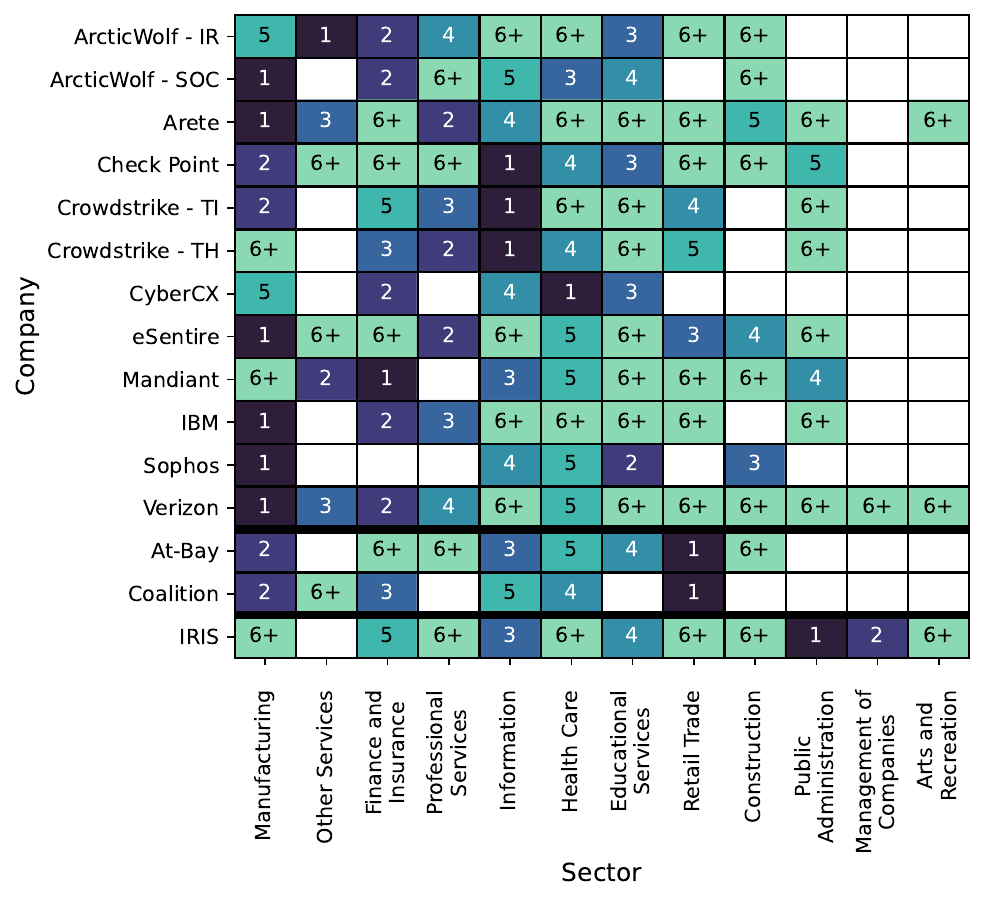}
    \caption{Reports' rank ordering of most frequently affected sectors. Although manufacturing is often ranked highly, a long tail of other sectors are as well, possibly due to sources' differing customer bases.}
    \label{fig:sector-heatmap}
\end{figure}

Most reports (16/21) provide information about the top targeted industry sectors.\footnote{This count excludes TrendMicro, which instead presents the most \textit{vulnerable} sectors according to a ``Cyber Risk Index'' computed using an undisclosed methodology possibly unconnected with adversary behavior.} 
Of these, 15 do so quantitatively, and 11 do so using a percentage of incidents occurring in each sector.
All recognizably use NAICS sector categories~\cite{naics}, such as Manufacturing or Finance, facilitating easy comparison.

\begin{figure}
    \centering
    \includegraphics[width=\linewidth]{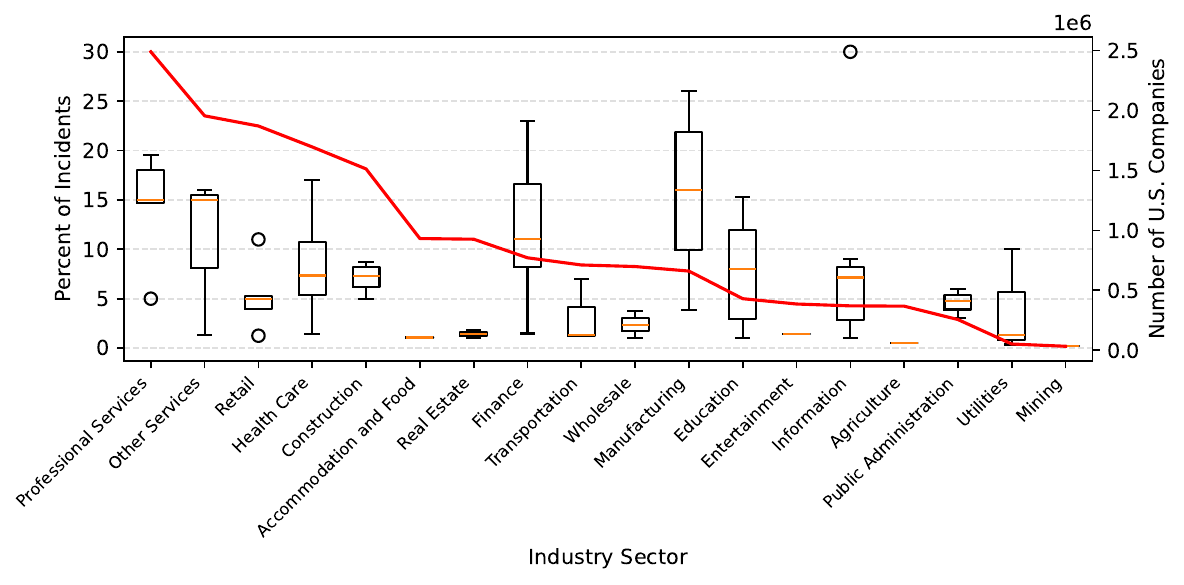}
    \caption{Reports of top targeted sectors. Compared with the total number of U.S. companies per sector, some sectors are disproportionately affected by incidents, though specific estimates vary. 
    }
    \label{fig:sector-boxplot}
\end{figure}

We observe very little consensus about which sectors are most often affected.  Most rank manufacturing within the top two, but beyond that show highly inconsistent rankings (Figure~\ref{fig:sector-heatmap}).
Nor do sources often agree numerically: while we see some consistency in the sectors \textit{not} frequently affected, estimates range widely on the scale of attacks on many highly affected sectors (Figure~\ref{fig:sector-boxplot}).
At the extreme, estimates for the finance sector (4.3\% of U.S. companies) range from 1.5\%--23\% of incidents (Coalition and IBM, respectively).

While a useful foundational statistic, the percent of incidents per sector (and consequent rank order) is hard to interpret on its own. First, the strength of these reports---their basis in first-party data---necessarily implies that their top affected sectors strongly depend on companies' customer bases. If finance companies rarely use Coalition for cyberinsurance and often contract IBM for incident response, the disparate values would make sense; however, we cannot find public evidence that would let us correct for this possibility.

Second, this naive metric does not account for the total number of companies in each industry sector.\footnote{We use data from NAICS.com, retrieved 12/17/25: \url{https://www.naics.com/business-lists/counts-by-naics-code/}} 
This means all conclusions from it may be subject to the base rate fallacy. For example, many reports calculate that 15--20\% of incidents occur in professional services, making it easily one of the top targeted sectors; however, it also comprises 14\% of U.S. businesses, so its incident rate is roughly as expected for a uniformly random distribution of incidents across sectors. 
This base rate fallacy problem is near-universal: only three sources (At-Bay, Coalition, IRIS) correct for this, by presenting relative frequencies of incidents per sector.

Ultimately, since sources have complementary visibility of the incident landscape, any individual report may mislead readers if read in isolation. While we lack sufficient sample information to compute aggregated statistics, we can nevertheless infer from the range of observed values that some sectors seem disproportionately affected by incidents: finance, manufacturing, education, information, government, and utilities.
We cautiously conclude that these critical infrastructure sectors experience significant attacks (by some definition) more frequently than the rest of the economy.

\section{Top Initial Access Vectors}
\label{sec:iavs}

Statistics on the causes of incidents are more commonly available for top \textit{initial access vectors} (IAVs) than for any other phase of the attack lifecycle (17/21 reports).
In this section, we compare what sources report about IAVs.
Although some broad-brush themes emerge, we also observe disagreement on most common IAVs, widely varying numerical estimates for their prevalence, and even inconsistencies within data sources.
Inconsistent schemas, missing methodological information, and gaps in the data contribute to prohibitive difficulty in diagnosing discrepancies.

\subsection{IAV Schema Structural Challenges}
\label{sec:schemarant}

No two reports from different sources use the same schema for IAVs.
The most similarity we see stems from language recognizably drawn from MITRE ATT\&CK, such as ``Valid Accounts'' (i.e., abuse of legitimate credentials, T1078); most reports (9/17) borrow at least some MITRE terminology, and three (CyberCX, IBM, IRIS) do so for every IAV.
Although Verizon encourages widespread adoption of its VERIS schema~\cite{veris}, we do not see its use in other companies' reports. 
Instead, we overwhelmingly observe that reports form bespoke IAV categorization schemas, which we form a codebook to analyze (Section~\ref{sec:codebook}).

Reports' schemas diverge on the definition of an IAV.
For instance, while ArcticWolf largely shapes its IAV categories around attacker actions (\qquote{ArcticWolf}{Email Spoofing}, \qquote{ArcticWolf}{Brute-Force Attack}), At-Bay predominantly outlines \qquote{At-Bay}{Initial Entry Vector} categories to be types of infrastructure (\qquote{At-Bay}{VPN}, \qquote{At-Bay}{Browser}).
To capture these concepts, we group our codebook categories into the following \textit{dimensions} of an IAV:
\begin{itemize}
    \item \textbf{Attack tactic}: The method or action the adversary takes. \textit{Examples}: vulnerability exploitation, phishing.
    \item \textbf{Targeted assets/infrastructure}: What assets or infrastructure they attack using their chosen tactic. \textit{Examples}: endpoint, exposed service.
    \item \textbf{Infrastructure used to target}: What infrastructure or tooling they leverage. \textit{Examples}: browser, email. 
    \item \textbf{Attacker capability}: A vantage point from which the adversary may launch their attack. \textit{Examples}: LAN access, physical access.
    \item \textbf{Impact}: What outcome occurs as a result of the attack. \textit{Examples}: ransomware/extortion, DoS.
    \item \textbf{Other}: Unknown, unspecified, or vague attack parameters. \textit{Examples}: ``Other,'' ``Misc. Malicious Incidents.'' 
\end{itemize}

\begin{figure}
    \centering
    \includegraphics[width=\linewidth]{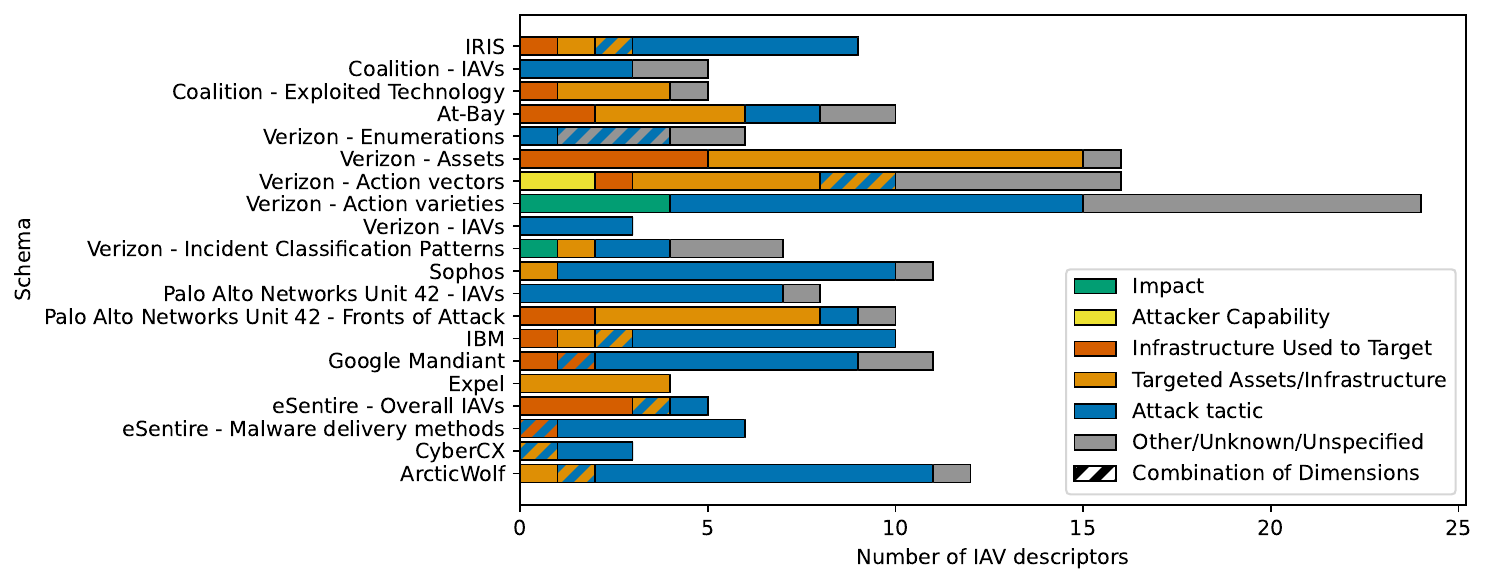}
    \caption{IAV dimensions included in each schema. The vast majority of sources mix together disparate types of information within the same schema, contributing to difficulties reconciling sources and interpreting overlapping categories.}
    \label{fig:schema-types}
\end{figure}

\noindent Systematizing these IAV dimensions enables us to identify structural differences and definitional challenges within reports' schemas.
First, the vast majority of reports mix multiple IAV dimensions together in the same schema (Figure~\ref{fig:schema-types}).
This raises questions about how to distinctly classify incidents.
For instance, Mandiant's \qquote{Mandiant}{web compromise} includes various forms of social engineering and exploitation techniques, including drive-by compromise and SEO poisoning, and yet is listed separately from \qquote{Mandiant}{exploit} IAVs.

Palo Alto Networks addresses multi-dimensionality by listing separate statistics for IAVs and ``fronts of attack'': the former entirely composed of attack tactics, the latter mostly of targeted assets. Coalition likewise separates IAVs from their ``exploited technology''. Verizon attempts to do similarly, presenting a litany of lists (e.g., ``Action varieties,'' ``Action vectors,'' ``Assets'') in addition to a shortlist of IAV attack techniques; however, most of its schemas still mix multiple of the IAV dimensions we identify.

Second, reports rarely disclose data completeness; only 2/17 reports mention how often an IAV was undetermined. Yet, these rare moments of transparency hint at substantial gaps in forensics data. Sophos reports that 9.69\% of all incidents it observes are of unknown cause, even after filtering to cases that \qquote{Sophos}{could be meaningfully parsed for information}; Coalition reports an unknown IAV for 30--40\% of ransomware claims, dominated by attacks via VPN and remote desktop software. Verizon acknowledges unknown values without quantifying them. They are, however, the only report to plot confidence intervals; the calculation method is unclear, but the willingness to report uncertainty is rare and laudable. We discuss data gaps further in Section~\ref{sec:discussion}.

One potential approach to the above challenges is to tag cases with \textit{all} applicable IAV features: e.g., both privilege misuse and external service.
Most existing reports do not seem to do this, however. Only 2/17---Verizon's DBIR and Cyentia's IRIS, both aggregators---give IAV lists that sum to more than 100\%.
Palo Alto Networks' list of IAVs sums to 100\%, but their \qquote{PAN}{fronts of attack} sum to more; the latter allows them to quantify cases where adversaries \qquote{PAN}{attacked their intended victim across multiple fronts}.
Six reports provide incomplete, ad hoc lists of IAVs, including one (CyberCX) with no quantification at all; none describe tagging incidents with multiple features. All remaining reports appear to treat IAV categories as mutually exclusive.

\subsection{Comparing Top IAVs}
\label{subsec:comparing_top_iavs}

Taking the above interpretation nuances into account, we now investigate what IAVs adversaries commonly use today.

\subsubsection{Rank order agreement}

\begin{figure}
    \centering
    \includegraphics[width=\linewidth]{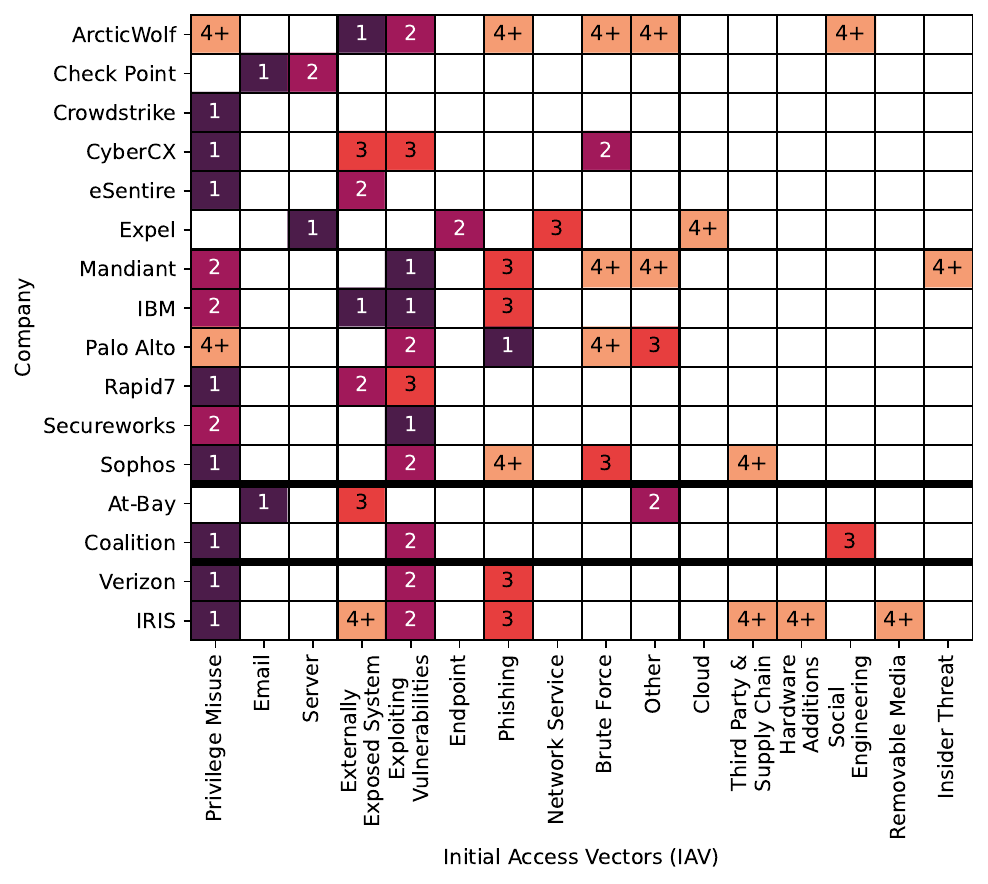}
    \caption{Reports' rankings of each IAV, where available (16/21 reports), for DFIRs, carriers, and aggregators; IAVs are sorted by median rank. Privilege misuse is the most commonly reported to be the top IAV, but only half of sources agree.}
    \label{fig:iav_ranks}
\end{figure}

We first investigate which IAVs are more common than which others. 
To do so, we look for consensus in reports' IAV rank orderings (Figure~\ref{fig:iav_ranks}).
Surprisingly, \textit{reports disagree on the basic question of which IAV is most common}.
The most frequently cited top IAV is privilege misuse, with nearly all reports listing it as common; however, only half place it at the top rank. Dissenting reports cite five other IAVs instead: most commonly, vulnerability exploitation, externally exposed systems, or email attacks. 
The lowest rank we observe for privilege misuse is 9th (ArcticWolf).
Supply chain attacks, cloud compromises, and insider threats are ranked as less common IAVs, in the rare cases when they are ranked at all.

Although reports display far from universal agreement, the often high rankings of privilege misuse and exploits suggest at least that these two are common.  
The two aggregators' identical top-3 rankings corroborate this, despite their different data sourcing. We stop short of a simple majority vote; a more reliable aggregation of results would require sample sizes, which we near-universally lack (Section~\ref{sec:scoping}).

\begin{figure}[t]
    \centering
    \includegraphics[width=0.8\linewidth]{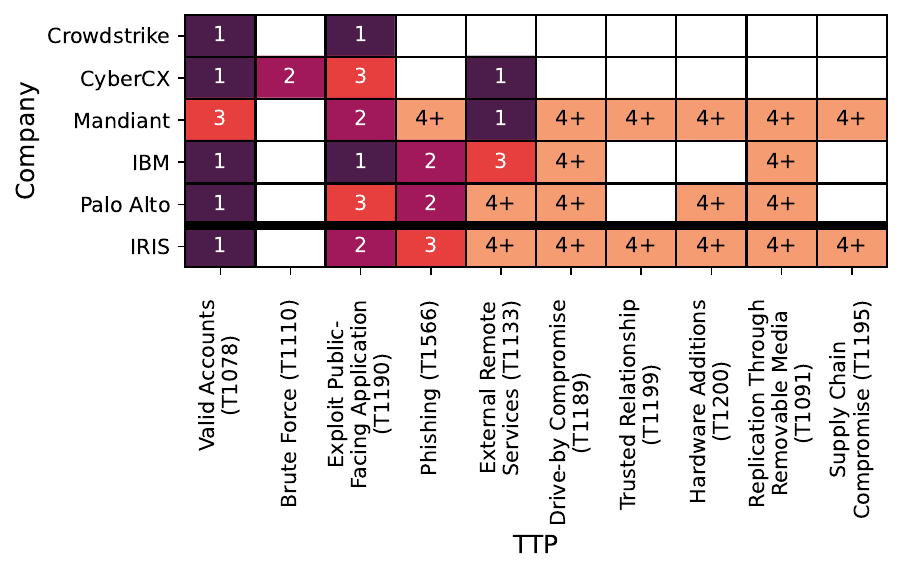}
    \caption{Reports' rankings of initial access TTPs, where available (5/19 reports). Agreement on top initial access TTPs is somewhat higher than for bespoke-classified IAVs.}
    \label{fig:ttp-ranks-2024}
\end{figure}

\paragraph{Agreement on MITRE TTPs}
A subset of reports (6/21) include data on the most common MITRE ATT\&CK tactics, techniques, and procedures (TTPs) used for initial access---a welcome opportunity to compare reports using shared definitions.
Indeed, use of MITRE appears to consolidate IAV descriptions (Figure~\ref{fig:ttp-ranks-2024}); some IAVs based on a type of infrastructure, such as ``email,'' are recast as an attack tactic.

MITRE's overlapping category definitions still complicate interpretation---in particular, Valid Accounts (T1078), External Remote Services (T1133), and Exploit Public-Facing Application (T1190)---but reports signal fairly consistently that all three are important. 
All but one of these reports places T1078 as either first or tied for first. The exception is Mandiant, which places it third. 
It is not clear whether Mandiant differs due to responding to a different set of incidents, or whether Mandiant simply leans toward classifying valid account access of an external service as T1133 instead of T1078. Beyond initial access, the signal all but disappears (Section~\ref{sec:not-iav}).

\paragraph{Internal Inconsistencies}
Although initial access TTP data itself seems relatively consistent, juxtaposing it with bespoke IAV breakdowns calls the quality of the data into question.
Two reports (PAN and Mandiant) include IAV statistics both for their own schema and for TTPs.
Surprisingly, \textit{both sources exhibit internal inconsistencies} (Table~\ref{tab:iav-vs-ttp}).
Notably, neither ranks the same IAV at the top of both lists.

We can offer no good hypothesis for the discrepancies. Attempting to reconcile the lists numerically by considering IAV and TTP definitions (Appendix~\ref{app:iav-ttp-diffs}) yields no complete explanation.
We observe that T1110 Brute Force does not appear in the initial access TTPs list for either document, despite the IAV lists implicating it in 7--13\% of cases; this may be because MITRE classifies it as a ``credential access'' tactic, not an ``initial access'' tactic. 
However, other discrepancies are independent of schema.
PAN's prevalence of T1566 Phishing (22\%) is numerically different from its IAV of \qquote{PAN}{phishing} (23\%); Mandiant likewise counts 14\% of cases as \qquote{Mandiant}{email phishing}, but 13.1\% as T1566 Phishing.

Nor are these documents the only cases of internal inconsistencies. Coalition's text estimates privilege misuse and exploits at 47\% and 29\% of ransomware cases, but its accompanying bar chart shows about 30\% and 20\%.

\begin{table*}[th!]
    \centering
    \footnotesize
    \begin{subtable}[b]{0.49\linewidth}
        \centering
        \begin{tabular}{p{1.3in} p{1.8in}}
            \toprule
            Top IAVs & Top Initial Access TTPs \\
            \midrule
            23\% Phishing & 41\% T1078 - Valid Accounts \\
            19\% Software/API Vulns & 22\% T1566 - Phishing \\ 
            17\% Other & 17\% T1190 - Exploit Public-Facing Application \\ 
            16\% Previously Compromised Credentials & 14\% T1133 - External Remote Services \\
            13\% Brute Force & 5\% T1189 - Drive-by Compromise \\
            8\% Other Social Engineering & 2\% T1091 - Replication Through Removable Media \\ 
            4\% IAM Misconfigs & 2\% T1200 - Hardware Additions \\ 
            \bottomrule
        \end{tabular}
        \caption{Palo Alto Networks Unit 42, ``Global Incident Response Report 2025''}
    \end{subtable}
    \hfill
    \begin{subtable}[b]{0.49\linewidth}
        \centering
        \begin{tabular}{l p{2in}}
            \toprule
            Top IAVs & Top Initial Access TTPs \\
            \midrule
            33\% Exploit & 22.4\% T1133 - External Remote Services \\
            16\% Stolen Creds & 22.2\% T1190 - Exploit Public-Facing Application \\ 
            14\% Email Phishing & 20.8\% T1078 - Valid Accounts \\
            9\% Web Compromise & 13.1\% T1566 - Phishing \\
            8\% Other & 4.8\% T1189 - Drive-by Compromise \\
            8\% Prior Compromise & 0.9\% T1199 - Trusted Relationship \\
            7\% Brute Force & 0.5\% T1091 - Replication Through Removable Media \\
            5\% Insider Threat & 0.2\% T1195 - Supply Chain Compromise \\
            & 0.2\% T1200 - Hardware Additions \\
            \bottomrule
        \end{tabular}
        \caption{Google Mandiant, ``M-Trends 2025 Report''}
    \end{subtable}
    \caption{Comparing top initial access vectors and top initial access TTPs for the two documents where both are reported. Both documents exhibit internal inconsistencies.}
    \label{tab:iav-vs-ttp}
\end{table*}

\subsubsection{Numerical agreement}
\label{sec:iav-numbers}

\begin{figure}
    \centering
    \includegraphics[width=\linewidth]{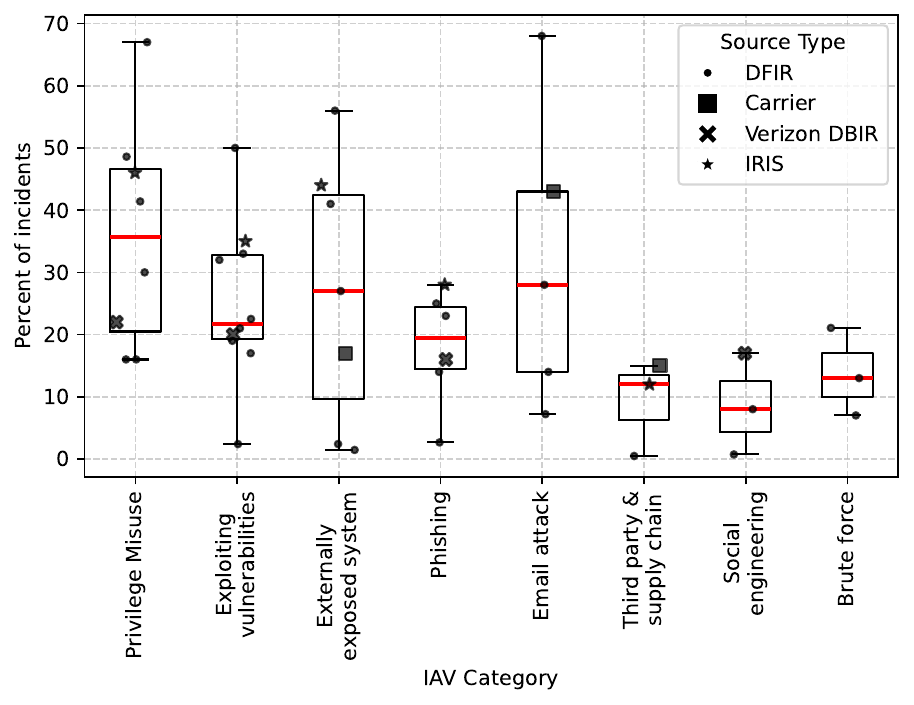}
    \caption{Reported percentages of incidents attributed to most commonly cited IAVs. Wide variance in sources' estimates casts doubt upon statistics' reliability and provides at best a noisy signal to defenders.}
    \label{fig:iav-prevalence}
\end{figure}

The data becomes even murkier when we investigate what proportion of incidents are attributable to each IAV. To make as direct a comparison as possible, we filter to only the numbers that reports give for \textit{overall} incidents, omitting those for particular incident categories (e.g., BEC or cloud-related). Even with this cautious comparison, we see high variance in prevalence estimates for many top incident categories (Figure~\ref{fig:iav-prevalence}).
The differences are not due to source type: DFIRs, carriers, and aggregators are comparably diverging and do not explain ranges' extremes.

To investigate the variance, we profile the most prominent IAVs as a series of case studies. (We additionally profile phishing and email attacks in Appendix~\ref{app:iav-phishing}.)

\paragraph{Privilege/Credential Misuse} 
Reports commonly indicate that credential use is a major IAV, at a median 35.7\% of incidents. 
However, estimates vary tremendously, from 16\% (Mandiant, PAN) to 67\% (Rapid7). Check Point provides a much higher non-causal estimate not specific to initial access, reporting that \qquote{Check Point}{90\% of breached companies previously had corporate credentials leaked in a stealer log}.

Diagnosing these inconsistencies is complicated by mismatched language.
While a few borrow MITRE's \qquote{IRIS,Crowdstrike,IBM}{Valid Accounts} terminology, the rest use a patchwork of labels from \qquote{PAN}{previously compromised credentials} to \qquote{Rapid7}{abuse of valid accounts and missing or lax enforcement of MFA}.
Mandiant's 16\% \qquote{Mandiant}{stolen credentials} may be substantially lower than most estimates if direct evidence of theft (e.g., infostealer logs) is required, but its threat report does not clarify. Although we infer the same broad concept---unauthorized use of legitimate accounts---the lack of standardization leaves room for potentially impactful definitional nuance.

Yet, inconsistent language alone is insufficient to explain the wide variance.
For instance, \qquote{IRIS,Crowdstrike,IBM}{Valid Accounts} estimates range from 30\% (IBM) to 46\% (IRIS).
Nor is breaking down by incident type sufficient: credential misuse in ransomware cases ranges from 0.9\% (ArcticWolf) to 47\% (Coalition). 
Ultimately, we are left to speculate on what other factors, such as data incompleteness or vantage point differences, may contribute to the vast divergence.

\paragraph{Vulnerability Exploitation} 
We observe moderately less spread for vulnerability exploits than privilege misuse. Most reports estimate exploit IAVs at 20--35\% of incidents, with a median of 22.5\%; but a few deviate considerably, ranging from 2.4\% (eSentire) to \qquote{Secureworks}{nearly 50\%} (Secureworks).

There are two broad groups of language used for this IAV.
The first is umbrella language for \textbf{all exploits}, ranging from \qquote{Secureworks}{unpatched vulnerabilities} to \qquote{PAN}{software/API vulnerabilities} to simply \qquote{Mandiant}{exploit}. Crowdstrike indirectly quantifies malware cases by stating \qquote{Crowdstrike}{79\% of the detections CrowdStrike observed were malware-free}.
The second is language specific to \textbf{exploits of public-facing services}. Theoretically, this scope should be a strict subset of all exploits, and thus quantitatively smaller; yet, this group includes both the lowest value (eSentire) and the second-highest (IRIS). 
We return to externally exposed systems in the next case study.

A few reports also break out specific classes of exploitation techniques from the main statistic. 
Following MITRE, Sophos, IRIS, and IBM present \qquote{Sophos,[IRIS,IBM]}{drive-by [compromise]} (0.48\%, 1\%, 2\%); the former additionally separates \qquote{Sophos}{malicious document} (0.24\%). There is general agreement that these classes of exploitation are rare for initial access. This may be cause to celebrate progress in endpoint protections. 
Ultimately, though, these values' small size also means they do not explain the variance in the overall exploit data.

\paragraph{Externally Exposed Systems}
There is less consensus for publicly exposed systems than for the last two IAVs, which it conceptually overlaps with: among the 9/17 reports that cover it, overall estimates range from 1.45\% (Sophos) to 56\% (Rapid7). 
Differing language complicates interpretation of the high variance.
Sophos' low estimate is for \qquote{Sophos}{unprotected host[s]}; this may simply be a last-resort category when a case cannot be classified as either privilege misuse or exploitation.
Rapid7's high estimate is for \qquote{Rapid7}{remote access to systems without multi-factor authentication (MFA)}---possibly a subset of their estimated 67\% \qquote{Rapid7}{abuse of valid accounts and missing or lax enforcement of MFA}.

Estimates specific to ransomware are rare (3/17) but consistently higher, ranging from 60--80\% (Coalition) to 92.6\% (ArcticWolf).
These reports all call out VPNs (40--66\%) and remote desktop software (14--30\%) as the external services compromised most often. 
Yet, \textit{how} these services are compromised remains unclear. 
ArcticWolf separates \qquote{ArcticWolf}{external remote access (e.g., RDP, VPN, RMM, etc.)} (59.4\%) from \qquote{ArcticWolf}{external exploit} (33.2\%)---the former a type of infrastructure, the latter how it was accessed. Mixing these IAV dimensions may tangibly affect data quality, as Coalition suggests roughly 15--20\% of VPN cases, and a smaller fraction of remote desktop cases\footnote{As Coalition's stacked bar chart has no numerical labels on bars, it is difficult to discern precisely. We present cautiously estimated ranges where we can do so meaningfully.}, are due to exploits.
Using its own terminology, Verizon corroborates overlap: \qquote{DBIR}{The percentage of edge devices and VPNs as a target on our exploitation of vulnerabilities action was 22\%}.\footnote{It is not clear to us which is given as a percentage of the other.}

Despite signals that IAV statistics differ for ransomware, inconsistent data composition disclosure (Section~\ref{sec:incident-types}) and data sparsity 
preclude further analysis of this confound.

\subsubsectionnoperiod{Are sector breakdowns meaningful?}
\label{sec:iav-sectors}

A few reports (3/17) present IAV prevalence breakdowns for select industry sectors. Some of the numerical differences are substantial: e.g., IBM's estimates of \qquote{IBM}{exploitation of public-facing applications} range from 20\% (finance and insurance) to 50\% (business and consumer services). We thus investigate whether we can extract consistent signals from this data.

Meaningfully comparing sector data is prohibitively difficult.
The three schemas are vastly different, with only four incident categories described in at least two reports, and only one (privilege misuse) described in all three.
For exploiting remote services, IBM describes \qquote{IBM}{exploiting public-facing applications} and \qquote{IBM}{external remote services} separately; we treat the former as a lower bound, and the sum of both (where available) as an upper bound.
There are also only three industry sectors for which all three reports present numerical data.
This leaves us with limited directly comparable data (Table~\ref{tab:iav-per-sector}). We see no discernible agreement.

\begin{table*}[th!]
    \centering
    \small
    \begin{tabular}{l lll ll ll ll}
        \toprule
         & \multicolumn{3}{c}{Privilege Misuse} & \multicolumn{2}{c}{Remote Exploit} & \multicolumn{2}{c}{Malware} & \multicolumn{2}{c}{Phishing} \\
        \cmidrule(lr){2-4}
        \cmidrule(lr){5-6}
        \cmidrule(lr){7-8}
        \cmidrule(lr){9-10}
        Sector & eSentire & IBM & Verizon 
            & eSentire & IBM
            & eSentire & Verizon
            & IBM & Verizon \\
        \midrule
        Manufacturing & 40--50\% & 21\% & 34\% 
            & $<5$\% & 29--50\% 
            & 35--45\% & 35\% 
            & -- & 19\% \\
        Finance & 25--35\% & 40\% & 30\% 
            & $<5$\% & 20--30\% 
            & 45--55\% & 14\% 
            & 30\% & 20\% \\
        Services & 30--40\% & 20\% & -- 
            & $<5$\% & $\ge 50$\% 
            & 45-55\% & 42\% 
            & 20\% & -- \\ 
        \bottomrule
    \end{tabular}
    \caption{Comparing top IAVs per sector where data is available and comparable. Ranges are presented where exact numbers are unclear.
    There is no discernible correlation among the three data sources.
    }
    \label{tab:iav-per-sector}
\end{table*}

We have no way to know definitively which report is closest to the truth, or even whether top IAVs meaningfully vary by industry sector. 
Indeed, per-sector results may be largely noise, especially since sample sizes (i.e., number of IR engagements) are not disclosed.
For example, IBM reports that \qquote{IBM}{drive-by compromise} constituted a mere 2\% of all cases, but fully 50\% of its government cases. If IBM had managed a total of 600 cases in 2024---comparable scale to other IR vendors---this would imply 12 drive-by cases, 18 government cases, and 9 cases in the intersection.
A single case could swing that 50\% value from less than 45\% to more than 55\%, not to mention a single adversary campaign. If IBM's IR operations were smaller scale at 200 cases, these values would be even more sensitive. Furthermore, all of these numbers again depend on each provider's customer base.
Although it is possible that meaningful differences exist between sectors, only by aggregating data across providers can we hope to gain a clear picture for where certain sectors most need to focus their efforts.

\subsection{IAV Temporal Trends}
\label{sec:longitudinal}

We next investigate how top IAVs have changed over time. To combat the wide variance in reports' IAV prevalence estimates (Section~\ref{sec:iav-numbers}), we look at estimates from the same source across multiple years, and ask whether the \textit{trend lines} from different sources show a consistent pattern.

Few direct longitudinal comparisons are possible. Sources change what they publish year to year: only seven of our sources have annual reports for the three consecutive years 2022--2024, and two of those (Palo Alto Networks and Coalition) did not publish top IAVs every year. Check Point published only limited ad hoc IAV statistics in 2024 and 2023, none of which are comparable across years.

Even for consistently published annual reports, comparing data across years can be nuanced, since \textit{no report uses the same IAV schema year to year}.
We infer that some differences may be due to less-common IAVs being sometimes absorbed into an ``Other'' group, while others may be due to schema refinements or relabelings over time.
For instance, ArcticWolf changes \qquote{ArcticWolf}{Historic Compromise} (2022) to \qquote{ArcticWolf}{Previously Compromised Credentials} (2023).
Sophos drops MITRE's \qquote{Sophos}{External Remote Services} (2023) in favor of \qquote{Sophos}{Unprotected host} (2024), a change accompanied by a precipitous numerical drop (64.94\% to 1.45\%) which suggests possible semantic re-scoping.
Perhaps the most consistent is Mandiant, which nevertheless reports on \qquote{Mandiant}{internet facing servers} for 2023 only and \qquote{Mandiant}{server compromise} for 2024 only.
Besides schema differences, ArcticWolf changes its scope: the 2024 report provides separate statistics for ransomware and for other non-BEC intrusions, while the 2023 report combines them, and the 2022 report does not specify an attack scope at all.

\begin{figure}
    \centering
    \includegraphics[width=0.92\linewidth]{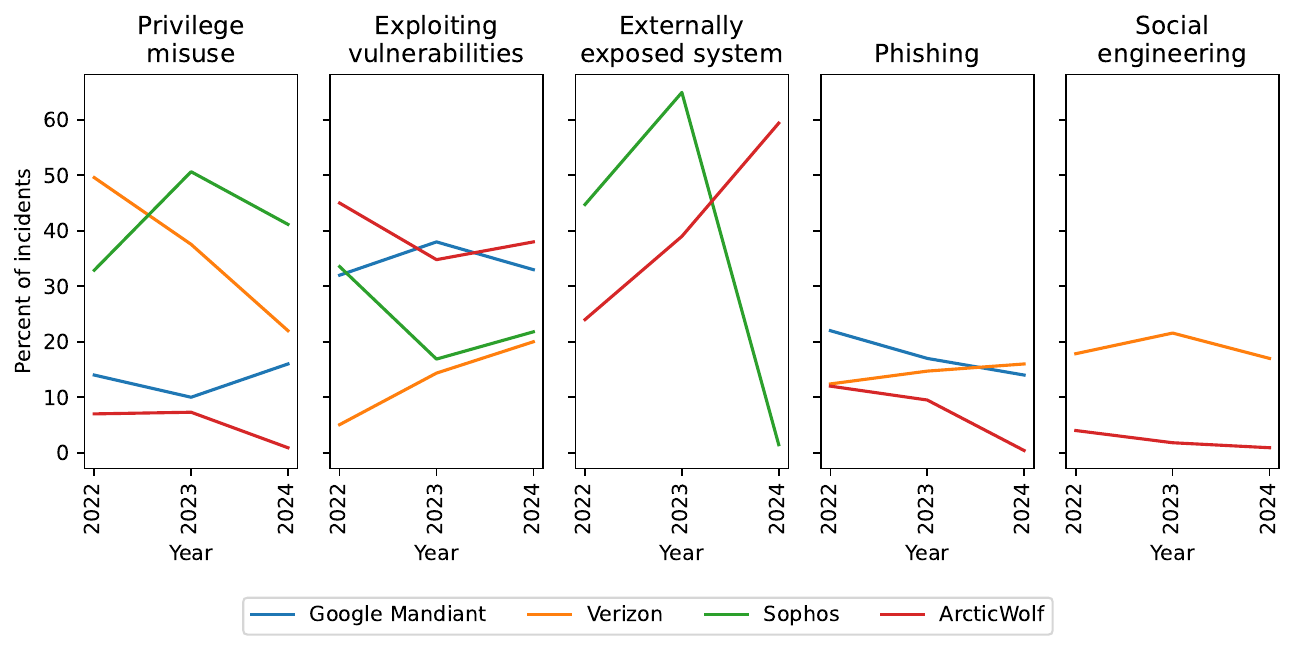}
    \caption{Change in IAV prevalence over time, where three-year trend data is available. Reliable temporal patterns are difficult to discern, though phishing and social engineering may be declining.}
    \label{fig:longitudinal}
\end{figure}

Accounting for these nuances, we cautiously draw per-report trends for each top IAV (Figure~\ref{fig:longitudinal}).
Commonly, we see more consistency within a single source across years than between sources in a single year.
Inconsistent fluctuations make temporal patterns hard to discern with confidence, though we tentatively guess that privilege misuse and vulnerability exploitation are roughly stable over time and phishing and social engineering are on a slow decline.

\section{Beyond Initial Access}
\label{sec:not-iav}

Reports rarely discuss adversary tactics quantitatively beyond initial access. Those that informally describe ``causes'' or ``root causes'' typically do so using initial access language but do not define explicitly. ArcticWolf is a rare exception; their report on 2023 data specifies that \qquote{ArcticWolf, 2023}{root cause analysis focuses on the methods used by threat actors to obtain initial access to the victim's systems}.
However, they drop this formalization for 2024, instead classifying cases by \qquote{ArcticWolf}{the best answer to the question, `What is the most impactful aspect of the attack?'}.

Non-IAV quantified results, where they exist, resist systematic comparison even more so than for IAVs. 
Nevertheless, we observe two opportunities for structured analysis: top ATT\&CK TTPs beyond initial access, and top CVEs.

\subsection{Non-IAV TTPs}

Lists of top ATT\&CK TTPs broadly, where available at all, are wildly inconsistent.
Only two reports in 2024 (Arete and Mandiant) have usable lists of top TTPs not specific to initial access.\footnote{Crowdstrike provides a heatmap without numbers, which we struggle to use reliably for this analysis.}
The top five TTPs in those two lists \textit{do not overlap at all}.
The top ten TTPs have only three elements in common: T1027 Obfuscated Files or Information (ranked 6 and 2 for Arete and Mandiant, respectively), T1082 System Information Discovery (ranked 1 and 6), and T1083 File and Directory Discovery (ranked 8 and 4).

Per-tactic TTP lists outside of initial access are also rare, with only Mandiant and Crowdstrike providing detailed breakdowns. Cyentia's IRIS report deliberately sidesteps this question, explaining that
\qquote{IRIS, p. 25}{While trending techniques within each [MITRE ATT\&CK] tactic are possible, this is already a long report}.
For other reports, it is not clear to what extent this conspicuous non-quantification 
is due to the choices of report writers or due to underdeveloped data collection. Regardless, we lack the visibility to draw robust conclusions.

\subsection{Top CVEs}
\label{sec:cves}

About half of reports from 2024 (11/21) highlight CVEs of highest concern from that year.
However, only 5 reports quantify the most commonly exploited CVEs.
Other reports strayed from this scope in one of two ways:
\begin{itemize}
    \item Profiling \qquote{Rapid7, Arete}{notable} (Rapid7, Arete)
    vulnerabilities, rather than commonly exploited ones. Crowdstrike, for instance, cites CVE identifiers 61 times anecdotally, but never lists which were the most commonly exploited.
    \item Using a proxy metric. IBM ranks the CVEs most often discussed on the dark web. TrendMicro ranks the \qquote{TrendMicro}{riskiest CVEs} using an undisclosed risk metric and then admits that \qquote{TrendMicro}{there have been no confirmed incidents of exploitation for any of them as of writing.}
\end{itemize}

\begin{figure}
    \centering
    \includegraphics[width=0.6\linewidth]{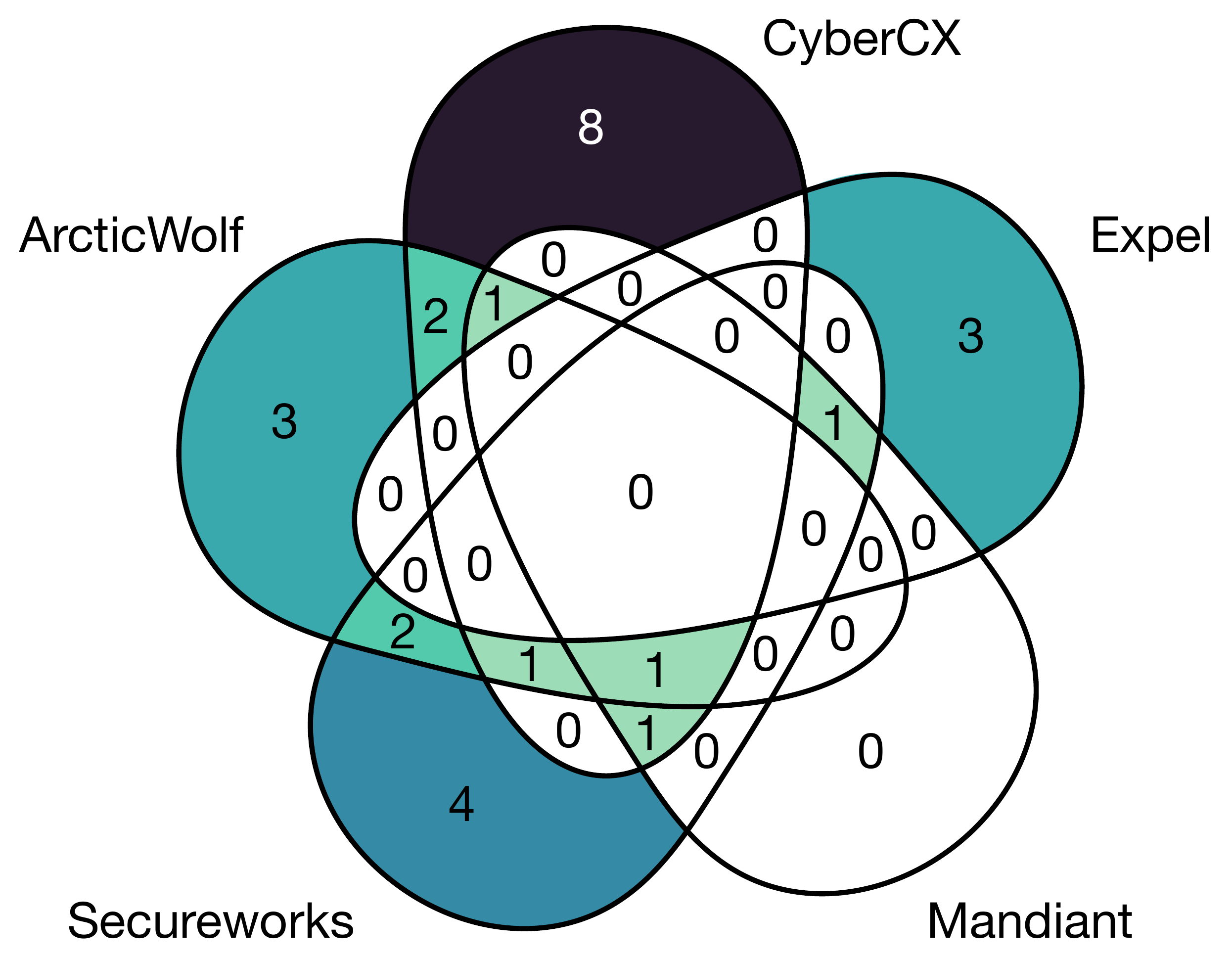}
    \caption{Overlap in reports' lists of most frequently exploited CVEs. Reports exhibit little agreement; no CVE appears in all five reports.}
    \label{fig:cve-overlap}
\end{figure}

Among the 5 reports with comparable data, we see very little agreement (Figure~\ref{fig:cve-overlap}).
Most strikingly, \textit{no CVE appears in all five reports' lists of most exploited CVEs.}
The most frequently cited vulnerability is CVE-2023-48788 (Fortinet), omitted only by Expel.
Four vulnerabilities appear in 3/5 reports: CVE-2023-3519 (Citrix), CVE-2024-21887 (Ivanti), CVE-2023-46805 (Ivanti), and CVE-2024-3400 (PAN-OS).
The remaining 22 CVEs are in the long tail.

We cannot identify the cause of these disagreements. They are not due to category semantics, as CVE IDs are standardized. To our knowledge, data from all five reports comes directly from IR engagements or managed SOCs. 
We have no visibility into other potential contributing factors: customer bases' different tech stacks, different incident types in scope, or statistical noise from small sample sizes.

CVE lists from intrusion detection systems disagree with the above 5 reports about as much as the 5 reports disagree with each other. Check Point's shortlist of \qquote{Check Point}{prominent and interesting} vulnerabilities, based in part on its IPS product, shares only 1 of 3 CVEs in common with the above 5 (CVE-2024-21887, Ivanti). Rapid7's \qquote{Rapid7}{non-exhaustive} CVE list, derived from its MDR product, has half of its elements (4/8) not appearing in any of the above 5 reports.
Check Point's and Rapid7's lists have no overlap with each other.\footnote{Amusingly, Rapid7's list includes CVE-2024-24919 in Check Point Security Gateways. It is unclear whether Check Point lacked telemetry to track this CVE, detected only low levels of exploitation for it, or declined to report on a vulnerability in their own product.}

Although top-CVE lists are not explicitly scoped to initial access, vulnerabilities in edge devices dominate all lists.
It is unclear whether this is due to adversaries predominantly using exploits during initial access, vulnerabilities in edge devices being fewer and more catastrophic than those found in other targeted systems, and/or forensics teams primarily checking for evidence of exploitation on edge devices.

\section{Mitigating Top Threats}
\label{sec:mitigations}

We next investigate how the industry's understanding of adversary tactics in the wild translates into concrete defenses for organizations.
We focus on 2024 reports that provide IAV data; of these 17, all but one (IRIS) provides recommended defenses. We find that reports commonly describe mitigations not only for initial access, but for other attack phases; and that even for commonly-discussed IAVs, reports surprisingly diverge on recommended defenses.

\subsection{Reports' Recommended Mitigations}

Reports suggest defenses across a wide range of attack phases (Appendix Table~\ref{tab:attack-techniques}).
The most commonly addressed tactic is initial access, with nearly all reports (16/17) suggesting some form of associated defense.
Although published data on adversary techniques beyond initial access is far less mature (Section~\ref{sec:not-iav}), reports nevertheless commonly describe defenses for other stages of an attack, including Impact (10), Credential Access (9), Execution (9), and Lateral Movement (8).
Though these defenses may be valuable, they are currently backed largely by anecdotes and intuition. 

For initial access, reports most commonly suggest defenses for external-facing services (T1190 and T1133), valid accounts (T1078), and phishing (T1566)---largely consistent with their top-ranked IAVs (Section~\ref{sec:iavs}).
We next analyze reports' suggested defenses for these techniques (Table~\ref{tab:mitigations}).

\paragraph{External-Facing Services}
Most reports (13/17, 76\%) describe defending external-facing services against remote exploits and/or remote access more broadly. Perhaps as a result of the infrastructure-centered scope, reports suggest a wide range of defenses (Table~\ref{tab:external_facing}).
The top two recommendations are patching (10/13, 77\%) and vulnerability scanning (7/13, 54\%). While this is logical common wisdom, the rise of mass-exploited zero-days (including some commonly cited as top exploited CVEs, Section~\ref{sec:cves}) and looming threat of AI-generated exploits suggests more is needed. However, no complementary controls are recommended by even half the reports. Notably, reducing the exposure of externally-accessible services---directly addressing the one defining feature of this IAV---only appears in 5/13 reports (38\%).

\paragraph{Valid Accounts}
Nearly all reports (15/17, 88\%) offer defensive suggestions for attacks on valid accounts.
Although this is consistent with reports frequently citing privilege misuse as a top IAV, the reports' proposed defenses are surprisingly fragmented (Table~\ref{tab:valid_accounts}). Only 10/15 (67\%) reports recommend MFA for preventing credential misuse; of those, only 3 explicitly specify a phishing-resistant implementation. Beyond that, reports suggest a patchwork of authorization restrictions, identity governance processes, and other exposure minimization; none are recommended by even half of reports. The long tail of recommendations, and lack of important specificity for MFA, sends a muddled message to defenders about how to prevent this very common IAV.

\paragraph{Phishing}
While phishing is typically not ranked as one of the topmost IAVs (Section~\ref{subsec:comparing_top_iavs}), nearly all reports (15/17, 88\%) provide suggested defenses for it (Table~\ref{tab:phishing})---possibly because of its role in multiple attack chains, or because the common wisdom around it is so deeply entrenched. All but one report recommends MFA and/or user training.
Strikingly, though, user training is recommended more often than MFA (12/15 vs.\ 11/15). This preference for human error-prone mitigations over technical defenses is concerning, given emerging evidence about the limited efficacy of training~\cite{ho2025understanding}; the one redeeming point is that most reports (9/16) cover both.
Encouragingly, too, we see more reports specify phishing resistant MFA for phishing prevention (7/11, 64\%) than for Valid Accounts---possibly reflecting greater salience of phishing-resistant properties in this threat context.

\begin{table}[t!]
    \centering
    \footnotesize
    \begin{subtable}[b]{0.49\columnwidth}
        \centering
        \footnotesize
        \rowcolors{1}{}{gray!25}
        \begin{tabularx}{\columnwidth}{Xc}
            \toprule
            Mitigation & Count \\
            \midrule
            Patch Management & 10 \\
            Vulnerability Scanning & 7 \\
            MFA (Phish-resistant)\textsuperscript{*} & 7 (1) \\ 
            Monitoring \& Logging & 6 \\
            Attack Surface Management & 5 \\
            Secure Configuration & 4 \\ 
            Access Control & 2 \\
            Cloud Security Posture Management & 2 \\
            NDR & 1 \\ 
            Zero Trust & 1 \\
            EDR & 1 \\ 
            \bottomrule
        \end{tabularx}
        \caption{External-facing services}
        \label{tab:external_facing}
    \end{subtable}
    \hfill
    \begin{subtable}[b]{0.49\columnwidth}
        \centering
        \footnotesize
        \rowcolors{1}{}{gray!25}
        \begin{tabularx}{\columnwidth}{Xc}
            \toprule
            Mitigation & Count \\
            \midrule
            MFA (Phish-resistant)\textsuperscript{*} & 10 (3) \\ 
            Least Privilege & 6 \\
            Access Control  & 5 \\
            IAM & 4 \\ 
            Zero Trust & 4 \\
            Credential Management & 3 \\
            Access Reviews & 2 \\
            Credential Exposure Monitoring & 2 \\ 
            Secrets Scanning & 2 \\
            Account Lifecycle Management & 2 \\
            \bottomrule
        \end{tabularx}
        \caption{Valid Accounts}
        \label{tab:valid_accounts}
    \end{subtable}
    \begin{subtable}[b]{\linewidth}
        \centering
        \footnotesize
        \rowcolors{1}{}{gray!25}
        \begin{tabular}{lc}
            \toprule
            Mitigation & Count \\
            \midrule
            Security Awareness and Training & 12 \\
            MFA (Phishing-resistant)\textsuperscript{*} & 11 (7) \\
            Email Security Gateway / Filtering & 4 \\
            Security Alerting & 1 \\
            DNS Filtering & 1 \\
            \bottomrule
        \end{tabular}
        \caption{Phishing}
        \label{tab:phishing}
    \end{subtable}
    \caption{Reports' recommended defenses for three widely-discussed adversary techniques.
    Long-tail suggestions send mixed messages to defenders. Surprisingly, training outnumbers MFA for phishing prevention. 
    \textsuperscript{*}MFA counts presented as: Total count of MFA (Count of phishing-resistant MFA).
    }
    \label{tab:mitigations}
\end{table}

\subsection{Product Descriptions}

Given the commercial interests of report authors, it is understandable that many (16/17) describe their products and services within their reports. If done well, such description can serve as a helpful positionality statement; if overdone, marketing can distract from data and convey unchecked bias.

Reports' marketing function is evident in their structure. A minority (5/16) sequester their product descriptions into a dedicated section at the beginning or end. Most, though, reinforce messaging at multiple points (10/16), including a few (4/16) that promote themselves across all sections.\footnote{We looked for correlation between data differences and companies’ advertised products, but did not see a clear result, due to noisy data and the breadth of companies’ product suites.}

A wide range of commercial offerings appear in reports. Unsurprisingly, many sources (10/16) describe their IR services. However, most (12/16) also describe products in other arms of the business, ranging from security training and threat hunting (CyberCX) to exposure management (Crowdstrike). 
Encouragingly, most reports (12/16) demonstrate appropriate restraint by describing their products without directly pushing them as a recommended solution.
However, some break this norm; in the most blatant cases (2/16), authors position their product or service as the sole or default way to implement a recommended defense, without acknowledging the solution class to which it belongs.

\section{Discussion}
\label{sec:discussion}

Interpreting industry reporting is surprisingly complex. In this section, we summarize what we can and cannot confidently conclude, the challenges hindering richer understanding, and how the community can move forward. 

\subsection{Lessons From Threat Reports}

The industry reports we analyzed provide a rough directional signal about how incidents commonly occur.
Across our data, three initial access vectors---privilege misuse, vulnerability exploitation, and externally exposed services---appear most consistently.
This is a reason for optimism: a concerted effort toward solving these few fundamental problems has the potential to vastly change today's security landscape.

Beyond that, though, we cannot confidently understand more about the incident landscape. While coarse-grained signals have value, the industry has demonstrated an appetite for finer-grained risk quantification~\cite{fair} which available data poorly supports. We do not know which of those top three IAVs dominates over the others; nor how incidents most commonly progress beyond initial access; nor which CVEs have been most commonly implicated in exploit cases. 
Sources make wildly varying estimates of how often techniques are used in practice, and sometimes even contradict themselves---where concrete statistics exist at all.
Nor do sources converge on how defenders should handle identified threats.
Without this foundation for describing how incidents occur, we are likely to continue to struggle to defend organizations.

\subsection{Fundamental Challenges for Incident Data}

Our analysis surfaces fundamental issues with how incident data is aggregated and presented. Opaque vantage point differences and inconsistent data collection form inextricable layers of interpretive challenges. We posit that solving these data problems is necessary to derive more meaningful conclusions about how incidents occur in practice.

\subsubsection{Methodological Transparency}

While many reports have a brief methodology section, data composition differences and inconsistent incident definitions---and incomplete disclosure thereof---introduce confounds that we fundamentally cannot tease apart.
Here, we outline questions we wish methodology sections would answer which would provide important context for interpreting results.

\paranoperiod{\textul{What} is being measured?}
\begin{itemize}
    \item What kinds of incidents are included, and in what proportions? For instance, are all intrusions counted, or only ones with a completed ransomware deployment or data breach? Are DoS, financial fraud, employee error, or false-alarm cases included? Catch-all language such as ``all incidents we responded to'' is not informative, as outside readers may be unfamiliar with what kinds of cases an IR team regularly takes on. 
    \item How is each kind of incident defined? For instance, does ``ransomware'' include all extortion, or only cases where data was encrypted? Defining terms can contextualize differing numbers, as well as highlight opportunities to standardize terminology across the industry.
    \item What categories of IAVs are incidents sorted into, and how are those categories defined? When multiple overlapping classifications apply, which is preferred? 
    \item How are ambiguous cases handled? For instance, is privilege misuse classified differently if the provenance of the misused credentials can be identified?
\end{itemize}

\paranoperiod{\textul{Who} is being measured?}
\begin{itemize}
    \item How many incidents are included in analysis? The size of an IR outfit does not determine its quality, but it indicates how much statistical noise to expect when interpreting analyses, and it informs how to merge results from multiple IR contributors of different sizes.
    \item What population of companies does the source resolve incidents for?
    How much international business does the source do, and in what regions?
    How much does the source work with larger or smaller companies?
    How many companies in each sector are represented in the data?
    Anonymization permitting, breakdowns for how these populations intersect are also valuable. 
\end{itemize}

\noindent Population differences inherent to companies' customer bases are expected and acceptable. 
Meta-analysis can account for differing vantage points and reduce noise, 
such as reconciling disagreements about affected sectors (Section~\ref{sec:sectors}) and disproportionate occurrence of IAVs (Section~\ref{sec:iav-sectors}),
but can only do so when concrete vantage point information is provided.

\subsubsection{Complexities in Classifying Incidents}

Classifying incidents is far from straightforward.
Consider, for instance, an adversary who harvests an employee's credentials through infostealer malware, identifies an unintentionally exposed service belonging to the company, and gains illegitimate access by logging into the service using the harvested credentials. It would be natural to classify this incident as \textbf{privilege misuse} due to the login, or \textbf{external remote access} due to the system targeted.
Arguably, though, the true IAV is the malware---classified as \textbf{vulnerability exploitation}, unless the employee fell victim to \textbf{social engineering} and installed it themselves. The incident may be inconsistently classified depending on who classifies it.

Gaps in forensics data may worsen this problem. Endpoint evidence may not not show how the infostealer was acquired; the misused credentials may not be traceable to the infostealer; and underdeveloped logging on the exposed service (or tampering by an attacker) may not make clear whether access was gained via using known credentials, brute-forcing the login, or exploiting a vulnerability. IBM acknowledges, though cannot solve, this difficulty:
\qquote{IBM (p. 12)}{It is almost impossible to trace back to the origin of the compromised credentials. It is likely, that for many valid accounts incidents, the actual infection vector was a premeditated credential phishing or infostealer malware campaign.}

To better quantify security risks, we must handle real-world complexity and ambiguity more effectively. Discussing unknowns in data is a strong first step rarely taken today (Section~\ref{sec:schemarant}).
Report writers need not sacrifice a tone of authority and expertise in acknowledging what they do not know; rather, doing so is a sign of intellectual clarity and honesty. Gaps in forensics data may not even be due to any shortcoming of incident responders, as critical logs in breached companies' systems may be incomplete or tampered with.
Documenting such gaps would not only inform efforts to quantify incident patterns, but also provide an opportunity to educate security teams about collecting and preserving logs that aid diagnosis and remediation.

\subsubsection{Requirements for a Standardized Schema}

Throughout analysis, inconsistent IAV schemas hindered fair comparison.
We struggled to identify whether near-synonymous language masks important semantic differences, tease apart overlapping categories, and draw robust conclusions for rarely-described IAVs. 
To enable better comparison and aggregation across multiple vantage points, we recommend coordinated industry effort to solve this schema problem, and propose that a unified IAV schema follow these design requirements:
\begin{itemize}
    \item Cover all major IAVs. Maintaining an ``other'' category is important to catch unusual cases, but anything classified as ``other'' is out of reach of rigorous analysis.
    \item Capture multiple dimensions of an IAV. For instance, separate \textit{what} infrastructure/asset was attacked from \textit{how} it was attacked. Section~\ref{sec:schemarant} outlines our systematization of the dimensions we observed in our data, which may serve as a starting point for report writers.
    \item Make IAV definitions mutually exclusive. Overlaps make classification ambiguous and hurt data quality.
    \item Leave flexibility for unknowns due to missing data. For instance, if it is known what exposed system was compromised, but not how, record the targeted infrastructure dimension while leaving the attack tactic as unknown. 
    Report where unknowns commonly arise.
    \item Consider a hierarchical framework. We made little use of data for ``social engineering'' (apart from phishing, usually tallied separately) since the subcategories presented were so disparate. Structured subcategories may give analysts an opportunity for additional granularity if they choose without fragmenting the overall picture.
\end{itemize}

Consistency across the industry is crucial for aggregating and comparing results.
There are multiple preexisting candidate schemas upon which the industry might standardize, but none of them satisfy all of the above design requirements.

\paragraph{MITRE ATT\&CK} On first glance, MITRE ATT\&CK seems a natural choice for sources to standardize on: it is widely used elsewhere in the industry~\cite{virkud2024does}, and it contains an Initial Access tactic broken down into a list of techniques. 

However, despite being well-positioned, it is not immune to structural issues. T1189 Drive-By Compromise is an attack tactic, but T1133 External Remote Services is a targeted infrastructure;
T1091 Replication Through Removable Media combines an attack tactic with a type of tool used. Indeed, many reports inherit schema problems from MITRE.

What's more, reports sometimes attribute initial access to techniques that MITRE does not categorize as IAVs.
Six reports describe brute-force attacks for initial access, which MITRE classifies as Credential Access (T1110).
ArcticWolf additionally includes figures for \qquote{ArcticWolf}{Email Spoofing}, which MITRE classifies as Defense Evasion (T1672).

MITRE ATT\&CK was designed to be a \qquote{MITRE ATT\&CK}{globally-accessible knowledge base of adversary tactics and techniques based on real-world observations}~\cite{mitre}. Notably, its TTPs are not designed to be comprehensive, mutually exclusive, or multidimensional---nor even to describe \textit{incidents}. It does not prove suitable for classifying IAVs because it was not designed to be. (Indeed, this is not the only setting where it has proven appealing but difficult to apply~\cite{virkud2024does}.)
As such, perhaps it is unsurprising that so many sources deviate from it, despite what they often conceptually borrow.

\paragraph{DBIR} Verizon encourages data sharing via their open-source VERIS schema~\cite{veris}, and uses VERIS when collecting and aggregating data for DBIR. However, we observe no reports besides DBIR using VERIS. While we cannot speak to other report writers' decisions, we can identify important shortcomings of the schema which may limit its use.

VERIS is one of the few schemas that consider multiple dimensions of an IAV. While we appreciate this effort, VERIS' dimensions are not well defined, making them difficult to navigate.
We count six distinct schemas with overlapping purposes that could all be plausibly interpreted as describing IAVs (Section~\ref{sec:schemarant}, Figure~\ref{fig:schema-types}).
In the extreme case, ``Action vectors'' span five dimensions in our systematization:
``VPN'' is a targeted technology; ``Email'' is infrastructure used to target; ``Exploitation of vulnerabilities via Web application'' combines a targeted technology with an attacker tactic; ``Physical access'' is an attacker capability; and ``Carelessness'' is too vague to classify.

The VERIS project accepts suggested schema changes, and it may evolve to be more usable with time. However, in its current form, we find its limited adoption understandable.

\paragraph{OWASP} We do not observe any reports using OWASP Top 10~\cite{owasp2021} for their IAV schemas.\footnote{We reference the 2021 OWASP categories as these were the most recent available at the time that the reports we study were written.}
OWASP serves a complementary purpose, targeting application developers rather than organizations which often purchase and integrate applications into a larger technical ecosystem. For example, phishing and externally exposed systems are concerns for organizations, but out of scope for OWASP.

\subsection{Toward Ecosystem-Wide Improvements}

Raising the bar for threat reports will require acknowledging the other commercial interests at play: reports double as marketing materials.
At times, this may distract from or undermine data-driven decision making.
It is not difficult to see how attention-grabbing profiles of exotic threat actors have more charismatic appeal than tables of statistics.
Likewise, DFIRs' near-universal failure to disclose gaps in their data may be driven by an incentive to appear omniscient, even if incomplete logs are not in their forensics experts' control; cyberinsurance firms may feel less of this pressure. 
For these reasons, some readers may find reports' shortcomings unsurprising.

Yet, we caution against unchecked cynicism. Despite flawed incentives, report writers ultimately aim to establish authority and credibility, and publishing trustworthy data remains an immensely valuable way to do so. Our results show that the credibility of IAV data is shaky today, and detail the severity of its shortfalls; but coordinated industry efforts can bring much-needed reforms. 
DFIR and cyberinsurance firms remain uniquely positioned to shed light on how real-world incidents unfold, and have the opportunity to be on the vanguard of this change. 

The positive examples of reporting practices we already observe give us reason for optimism.
For instance, we refer readers to the methodology section from Palo Alto Networks Unit 42 Global Incident Response Report 2025. While its dataset and methodology descriptions often still fall short of the specificity and quantification we hope for, they are leagues ahead of most threat reports. We also point to Sophos' Active Adversary Report series for its uncommon clarity and transparency, though its reports are not best read standalone. Finally, despite our qualms with VERIS, we applaud Verizon's DBIR for its intellectual humility and data-sharing practices.

Each DFIR and cyberinsurance firm has complementary visibility of incidents. Individually, they provide a disparate patchwork of observations; but collectively, they have powerfully broad visibility into how incidents occur in practice. Only by aggregating data from across the industry can we fully realize this potential.
We strongly encourage the formation of a data sharing network where companies can pool their data into something more than the sum of its parts.

Aligning incentives for sharing is nontrivial. We suggest three paths forward. 
First, harmonizing incident classification industry-wide will reduce friction for establishing a standard data-sharing protocol. To start, MITRE revises ATT\&CK regularly and can address its overlapping definitions.
Beyond MITRE, while we offer potential IAV dimensions for an incident schema to capture, engagement with industry will be crucial for vetting and refining the framework.
Second, data-sharing will require agreeing on a trusted central forum for coordination. Existing consortiums~\cite{cidawg, netdil-board} provide a natural venue, and firms' willingness to participate in them and publish reports suggests deeper collaboration is possible.
Finally, creating a compelling incentive is vital. Firms must protect the confidentiality of their breached customers, as well as any sensitive operational details; the benefit to firms must be worth the risk of inadvertent disclosure. Tying data-sharing to reputation---data only accepted for aggregation if it meets a quality standard---may be one way to create a benefit, by making participation marketable.
We encourage further ideas from the community, and remain optimistic that coordinated efforts can enable more rigorous security quantification.

\section{Conclusion}

Understanding the causes of incidents remains an elusive goal for defenders. This work describes our best attempt to leverage incident response and insurance providers' inside perspectives, as evidenced by their published reports, to learn 
how incidents occur. 
Throughout analysis, we were stymied by missing information, inconsistent data schemas, and contradictory results. Answers to basic questions, such as the top IAV in incidents, are murky at best.
These sources' inside perspectives remain our best hope for rigorously studying incidents.
Truly realizing the strength of these perspectives, though, will require stronger community coordination and data sharing practices. We hope that this work serves as a catalyst and foundation for these conversations.

\section*{Acknowledgments}

We thank Olga Livingston, Stijn Pletinckx, Parker Ruth, and members of the Stanford Empirical Security Research Group for helpful discussions and feedback. This work was supported in part by a Sloan Research Fellowship and the National Science Foundation under Grant Number \#2319080 and \#2540803. Any opinions, findings, and conclusions or recommendations expressed in this material are those of the author(s) and do not necessarily reflect the views of the NSF or other funding organizations.

\bibliographystyle{IEEEtran}
\bibliography{refs}

\appendices 
\section{IAV Codebook}
\label{app:iav-codebook}

Table~\ref{tab:codebook} shows the list of codes we applied to the IAV descriptors in industry reports, systematized into IAV dimensions.
Our codebook is designed to be reflective of the language and concepts we encountered in the reports we studied; it is not designed as a new suggested IAV schema. 

\begin{table}[th!]
    \footnotesize
    \centering
    \begin{tabular}{p{1.65in}}
        \toprule
        \textbf{Impact} \\
        $\cdot$ Accidental data leak \\
        $\cdot$ Lost/stolen assets \\
        $\cdot$ ``Intrusions'' (minus ransomware) \\
        $\cdot$ Extortion and ransomware \\
        $\cdot$ BEC and fraud \\
        $\cdot$ DoS \\
        \cmidrule{1-1}
        \textbf{Infrastructure Used to Target} \\
        $\cdot$ Browser \\
        $\cdot$ Email attack \\
        $\cdot$ Media (incl. USB, documents, etc.) \\
        \cmidrule{1-1}
        \textbf{Targeted Assets/Infrastructure} \\
        $\cdot$ Server \\
        $\cdot$ Endpoint \\
        $\cdot$ Person \\
        $\cdot$ Cloud-related \\
        $\cdot$ Network service \\
        $\cdot$ Externally exposed system \\
        \bottomrule
    \end{tabular}
    \hfill
    \begin{tabular}{p{1.3in}}
        \toprule
        \textbf{Attacker Capability} \\
        $\cdot$ Physical access \\
        $\cdot$ LAN access \\
        \midrule
        \textbf{Attack Tactic} \\
        $\cdot$ Social engineering \\
        $\cdot$ Phishing \\
        $\cdot$ MFA bypass \\
        $\cdot$ Exploiting vulnerabilities \\
        $\cdot$ Hardware additions \\
        $\cdot$ Privilege misuse \\
        $\cdot$ Brute force \\
        $\cdot$ Insider threat \\
        $\cdot$ Third party \& supply chain \\
        \midrule
        \textbf{Other} \\
        $\cdot$ Unknown/unattributed \\
        $\cdot$ Too vague to be useful \\
        $\cdot$ Not initial access \\
        $\cdot$ Other - other \\
        \bottomrule
    \end{tabular}
    \caption{Codebook for IAV descriptors.}
    \label{tab:codebook}
\end{table}


\section{Companies Investigated and Reports Included}

Table~\ref{tab:appendix-reports} shows the set of companies included in our search for reports, the means by which we identified companies, and the availability of reports from each company.


\begin{table*}[th!]
    \centering
    \footnotesize
    \setlength{\tabcolsep}{3pt}
    \renewcommand{\arraystretch}{1.0}
    \begin{minipage}[t]{0.48\textwidth}
        \centering
        \begin{tabular}{p{1.5cm} p{2.5cm} cc@{\hspace{1.5em}}cccc}
            \toprule
            & & \multicolumn{2}{c}{Reports} & \multicolumn{4}{c}{Found Via} \\
            \cmidrule(lr){3-4} \cmidrule(lr){5-8}
            Type & Company & \rot{Any} & \rot{In-Scope} & \rot{CIDAWG} & \rot{Gartner} & \rot{Forrester} & \rot{NetDil} \\
            \midrule
Cyberinsurer & AIG & \fullcirc & \fullcirc & \fullcirc & \emptycirc & \emptycirc & \emptycirc \\
Cyberinsurer & AON & \fullcirc & \emptycirc & \fullcirc & \emptycirc & \emptycirc & \fullcirc \\
Cyberinsurer & AXA XL & \emptycirc & \emptycirc & \fullcirc & \emptycirc & \emptycirc & \emptycirc \\
Cyberinsurer & AXIS Capital & \emptycirc & \emptycirc & \fullcirc & \emptycirc & \emptycirc & \fullcirc \\
DFIR & Accenture & \fullcirc & \emptycirc & \emptycirc & \emptycirc & \fullcirc & \emptycirc \\
Cyberinsurer & Aegis & \emptycirc & \emptycirc & \fullcirc & \emptycirc & \emptycirc & \emptycirc \\
DFIR & Ankura & \fullcirc & \emptycirc & \fullcirc & \fullcirc & \emptycirc & \fullcirc \\
DFIR & Aon Stroz Friegberg & \emptycirc & \emptycirc & \emptycirc & \emptycirc & \fullcirc & \fullcirc \\
Cyberinsurer & Arch & \emptycirc & \emptycirc & \fullcirc & \emptycirc & \emptycirc & \emptycirc \\
DFIR & ArcticWolf & \fullcirc & \fullcirc & \fullcirc & \fullcirc & \emptycirc & \fullcirc \\
DFIR & Arete & \fullcirc & \fullcirc & \fullcirc & \emptycirc & \emptycirc & \fullcirc \\
Cyberinsurer & Ascot Group & \emptycirc & \emptycirc & \fullcirc & \emptycirc & \emptycirc & \emptycirc \\
Cyberinsurer & At-Bay & \fullcirc & \fullcirc & \fullcirc & \emptycirc & \emptycirc & \emptycirc \\
DFIR & Atos - Eviden & \emptycirc & \emptycirc & \fullcirc & \fullcirc & \emptycirc & \emptycirc \\
DFIR & Avasek & \fullcirc & \emptycirc & \fullcirc & \emptycirc & \emptycirc & \fullcirc \\
DFIR & BlackBerry & \emptycirc & \emptycirc & \emptycirc & \fullcirc & \emptycirc & \emptycirc \\
DFIR & BlueVoyant & \fullcirc & \emptycirc & \emptycirc & \fullcirc & \emptycirc & \emptycirc \\
DFIR & Booz Allen Hamilton & \fullcirc & \emptycirc & \fullcirc & \fullcirc & \fullcirc & \fullcirc \\
DFIR & CDW & \fullcirc & \emptycirc & \emptycirc & \emptycirc & \emptycirc & \fullcirc \\
Cyberinsurer & CFC & \emptycirc & \emptycirc & \fullcirc & \emptycirc & \emptycirc & \emptycirc \\
DFIR & Cado Security & \fullcirc & \emptycirc & \emptycirc & \fullcirc & \emptycirc & \emptycirc \\
DFIR & Charles River Associates & \emptycirc & \emptycirc & \emptycirc & \emptycirc & \emptycirc & \fullcirc \\
DFIR & Check Point Software Technologies & \fullcirc & \fullcirc & \emptycirc & \fullcirc & \emptycirc & \emptycirc \\
Cyberinsurer & Chubb & \fullcirc & \emptycirc & \fullcirc & \emptycirc & \emptycirc & \emptycirc \\
DFIR & Cisco & \emptycirc & \emptycirc & \emptycirc & \fullcirc & \fullcirc & \emptycirc \\
Cyberinsurer & Coalition & \fullcirc & \fullcirc & \fullcirc & \emptycirc & \emptycirc & \emptycirc \\
DFIR & Coveware & \fullcirc & \fullcirc & \emptycirc & \fullcirc & \emptycirc & \fullcirc \\
Cyberinsurer & Cowbell & \fullcirc & \emptycirc & \fullcirc & \emptycirc & \emptycirc & \emptycirc \\
DFIR & Crowdstrike & \fullcirc & \fullcirc & \fullcirc & \fullcirc & \fullcirc & \fullcirc \\
DFIR & CyberCX & \fullcirc & \fullcirc & \fullcirc & \fullcirc & \emptycirc & \fullcirc \\
DFIR & Cybereason & \fullcirc & \emptycirc & \emptycirc & \fullcirc & \emptycirc & \fullcirc \\
DFIR & Cyderes & \emptycirc & \emptycirc & \emptycirc & \fullcirc & \emptycirc & \emptycirc \\
DFIR & Cypfer & \emptycirc & \emptycirc & \emptycirc & \emptycirc & \emptycirc & \fullcirc \\
DFIR & Dell & \fullcirc & \emptycirc & \emptycirc & \fullcirc & \emptycirc & \emptycirc \\
DFIR & Deloitte & \fullcirc & \emptycirc & \emptycirc & \emptycirc & \fullcirc & \fullcirc \\
DFIR & Digital Asset Redemption & \emptycirc & \emptycirc & \emptycirc & \emptycirc & \emptycirc & \fullcirc \\
DFIR & EY & \emptycirc & \emptycirc & \emptycirc & \emptycirc & \fullcirc & \emptycirc \\
DFIR & Enduir & \emptycirc & \emptycirc & \emptycirc & \emptycirc & \emptycirc & \fullcirc \\
DFIR & eSentire & \fullcirc & \fullcirc & \emptycirc & \fullcirc & \emptycirc & \fullcirc \\
Cyberinsurer & Everest & \emptycirc & \emptycirc & \fullcirc & \emptycirc & \emptycirc & \emptycirc \\
DFIR & Expel & \fullcirc & \fullcirc & \emptycirc & \emptycirc & \emptycirc & \fullcirc \\
DFIR & Fenix24 & \emptycirc & \emptycirc & \emptycirc & \emptycirc & \emptycirc & \fullcirc \\
Cyberinsurer & Gallagher Re & \fullcirc & \emptycirc & \fullcirc & \emptycirc & \emptycirc & \emptycirc \\
DFIR & Google Mandiant & \fullcirc & \fullcirc & \emptycirc & \fullcirc & \fullcirc & \fullcirc \\
DFIR & Group-IB & \fullcirc & \fullcirc & \emptycirc & \fullcirc & \emptycirc & \emptycirc \\
DFIR & GuidePoint Security & \fullcirc & \emptycirc & \emptycirc & \fullcirc & \emptycirc & \fullcirc \\
Cyberinsurer & Guy Carpenter & \fullcirc & \emptycirc & \fullcirc & \emptycirc & \emptycirc & \emptycirc \\
            \bottomrule
        \end{tabular}
    \end{minipage}
    \hfill
    \begin{minipage}[t]{0.48\textwidth}
        \centering
        \begin{tabular}{p{1.5cm} p{2.5cm} cc@{\hspace{1.5em}}cccc}
            \toprule
            & & \multicolumn{2}{c}{Reports} & \multicolumn{4}{c}{Found Via} \\
            \cmidrule(lr){3-4} \cmidrule(lr){5-8}
            Type & Company & \rot{Any} & \rot{In-Scope} & \rot{CIDAWG} & \rot{Gartner} & \rot{Forrester} & \rot{NetDil} \\
            \midrule
DFIR & Halcyon & \fullcirc & \emptycirc & \emptycirc & \emptycirc & \emptycirc & \fullcirc \\
DFIR & IBM & \fullcirc & \fullcirc & \emptycirc & \fullcirc & \fullcirc & \emptycirc \\
Aggregator & IRIS & \fullcirc & \fullcirc & \emptycirc & \emptycirc & \emptycirc & \emptycirc \\
DFIR & Ingalls Information Security & \emptycirc & \emptycirc & \emptycirc & \fullcirc & \emptycirc & \emptycirc \\
DFIR & Intersec Worldwide & \fullcirc & \emptycirc & \emptycirc & \fullcirc & \emptycirc & \emptycirc \\
DFIR & KPMG & \fullcirc & \emptycirc & \emptycirc & \emptycirc & \fullcirc & \fullcirc \\
DFIR & Kivu Consulting & \emptycirc & \emptycirc & \emptycirc & \emptycirc & \emptycirc & \fullcirc \\
DFIR & Kroll & \fullcirc & \fullcirc & \emptycirc & \fullcirc & \fullcirc & \fullcirc \\
DFIR & Kudelski Security & \fullcirc & \emptycirc & \emptycirc & \fullcirc & \emptycirc & \emptycirc \\
Cyberinsurer & Lockton & \fullcirc & \emptycirc & \fullcirc & \emptycirc & \emptycirc & \emptycirc \\
Cyberinsurer & Lockton Re & \fullcirc & \emptycirc & \emptycirc & \emptycirc & \emptycirc & \emptycirc \\
Cyberinsurer & MMC & \fullcirc & \emptycirc & \fullcirc & \emptycirc & \emptycirc & \emptycirc \\
Cyberinsurer & Marsh & \fullcirc & \emptycirc & \fullcirc & \emptycirc & \emptycirc & \emptycirc \\
DFIR & Mitiga & \fullcirc & \emptycirc & \emptycirc & \fullcirc & \emptycirc & \emptycirc \\
DFIR & mnemonic & \fullcirc & \emptycirc & \emptycirc & \fullcirc & \emptycirc & \emptycirc \\
DFIR & MoxFive & \fullcirc & \emptycirc & \fullcirc & \emptycirc & \emptycirc & \fullcirc \\
Cyberinsurer & Munich Re & \fullcirc & \emptycirc & \fullcirc & \emptycirc & \emptycirc & \emptycirc \\
DFIR & N1 Discovery & \emptycirc & \emptycirc & \emptycirc & \emptycirc & \emptycirc & \fullcirc \\
DFIR & NCC Group & \fullcirc & \emptycirc & \emptycirc & \fullcirc & \emptycirc & \emptycirc \\
Aggregator & NetDiligence & \fullcirc & \fullcirc & \emptycirc & \emptycirc & \emptycirc & \emptycirc \\
DFIR & Optiv Security & \fullcirc & \emptycirc & \emptycirc & \fullcirc & \emptycirc & \emptycirc \\
DFIR & Orange Cyberdefense & \fullcirc & \fullcirc & \emptycirc & \fullcirc & \emptycirc & \emptycirc \\
DFIR & PNG Cyber & \emptycirc & \emptycirc & \emptycirc & \emptycirc & \emptycirc & \fullcirc \\
DFIR & PWC & \fullcirc & \emptycirc & \emptycirc & \emptycirc & \fullcirc & \emptycirc \\
DFIR & Palo Alto Networks Unit 42 & \fullcirc & \fullcirc & \emptycirc & \fullcirc & \fullcirc & \fullcirc \\
DFIR & Pondurance & \emptycirc & \emptycirc & \emptycirc & \emptycirc & \emptycirc & \fullcirc \\
DFIR & RSM US LLP & \emptycirc & \emptycirc & \emptycirc & \emptycirc & \emptycirc & \fullcirc \\
DFIR & Rapid7 & \fullcirc & \fullcirc & \emptycirc & \fullcirc & \emptycirc & \emptycirc \\
DFIR & Red Canary & \fullcirc & \emptycirc & \emptycirc & \emptycirc & \emptycirc & \fullcirc \\
DFIR & Redpoint Cybersecurity & \emptycirc & \emptycirc & \emptycirc & \emptycirc & \emptycirc & \fullcirc \\
Cyberinsurer & Resilience & \emptycirc & \emptycirc & \fullcirc & \emptycirc & \emptycirc & \emptycirc \\
DFIR & Secureworks & \fullcirc & \fullcirc & \emptycirc & \fullcirc & \emptycirc & \fullcirc \\
DFIR & Securit360 & \emptycirc & \emptycirc & \emptycirc & \emptycirc & \emptycirc & \fullcirc \\
DFIR & SecurityHQ & \emptycirc & \emptycirc & \emptycirc & \fullcirc & \emptycirc & \emptycirc \\
DFIR & SentinelOne & \emptycirc & \emptycirc & \emptycirc & \emptycirc & \emptycirc & \fullcirc \\
DFIR & Sophos & \fullcirc & \fullcirc & \emptycirc & \emptycirc & \emptycirc & \fullcirc \\
DFIR & SureFire Cyber & \fullcirc & \emptycirc & \fullcirc & \emptycirc & \emptycirc & \fullcirc \\
Cyberinsurer & Swiss Re & \fullcirc & \emptycirc & \fullcirc & \emptycirc & \emptycirc & \emptycirc \\
DFIR & Sygnia & \emptycirc & \emptycirc & \emptycirc & \fullcirc & \emptycirc & \emptycirc \\
DFIR & The Cyber Doctor, LLC & \emptycirc & \emptycirc & \emptycirc & \emptycirc & \emptycirc & \fullcirc \\
Cyberinsurer & Travelers/Corvus & \fullcirc & \fullcirc & \fullcirc & \emptycirc & \emptycirc & \fullcirc \\
DFIR & TrendMicro & \fullcirc & \fullcirc & \fullcirc & \emptycirc & \emptycirc & \fullcirc \\
DFIR & Trustwave & \fullcirc & \emptycirc & \emptycirc & \fullcirc & \emptycirc & \emptycirc \\
Aggregator & Verizon DBIR & \fullcirc & \fullcirc & \emptycirc & \emptycirc & \emptycirc & \emptycirc \\
DFIR & ZeroDown & \emptycirc & \emptycirc & \emptycirc & \emptycirc & \emptycirc & \fullcirc \\
Cyberinsurer & Zurich Re & \emptycirc & \emptycirc & \fullcirc & \emptycirc & \emptycirc & \emptycirc \\
            \bottomrule
        \end{tabular}
    \end{minipage}
    \caption{Companies searched for threat reports. 
``In-Scope Reports'' indicates reports containing quantitative incident data suitable for our analysis, 
while ``Any Reports'' includes all the publicly available reports analyzed. 
The ``Found Via'' columns show discovery through industry forums (CIDAWG, NetDiligence) and 
analyst firm coverage (Gartner, Forrester). 
A minority of firms publish in-scope reports; DFIRs do so more often than cyberinsurers (28\% vs. 16\%).
}
    \label{tab:appendix-reports}
\end{table*}

Table~\ref{tab:reports} details the reports we include in our analysis based on 2024 data, along with their disclosures of data composition. We additionally include editions of the following reports from the preceding two years:
ArcticWolf Threat Report, Check Point Cyber Security Report, Mandiant M-Trends, Sophos Active Adversary Report, Verizon Data Breach Investigations Report.

\begin{table*}[ht!]
    \centering
    \footnotesize
    \rowcolors{1}{}{gray!25}
    \begin{tabularx}{\textwidth}{l@{\,\,}p{0.55in} X p{0.57in} p{0.82in} l c@{\,\,}c@{\,\,}p{0.2in} c}
        \toprule
        Type & Company & Report Name & Data Time Span & Data Sourcing$^{\dagger}$ & HQ 
            & Geo & Sector$^{\ddagger}$ & Sample size$^{\dagger\dagger}$ 
            & Scope$^{\ddagger\ddagger}$ \\ 
        \midrule
        DFIR & ArcticWolf & ArcticWolf Threat Report 2025 & Oct 1, 2023 -- Sept 30, 2024 & IR & US 
            & \emptycirc & \fullcirc & \emptycirc 
            & \fullcirc \\ 
        DFIR & ArcticWolf & ArcticWolf Security Operations 2024 Report & May 1, 2023 -- Apr 30, 2024 & SOC & US
            & \emptycirc & \fullcirc & \fullcirc 
            & \halfcirc \\
        DFIR & Arete & Annual Crimeware Report: 2024 Trends and Highlights & 2024 & IR & US 
            & \emptycirc & \fullcirc & \emptycirc 
            & \emptycirc \\ 
        DFIR & Check Point Software Technologies & The State of Cyber Security 2025: Top threats, emerging trends, and CISO recommendations & Jan 2024 -- Dec 2024 & Product telemetry, IR, TI & IL
            & \emptycirc & \fullcirc & \halfcirc 
            & \fullcirc \\
        DFIR & Crowdstrike & Crowdstrike 2025 Global Threat Report & 2024 & Product telemetry, TI, TH & US 
            & \fullcirc & \fullcirc & \emptycirc 
            & \emptycirc \\ 
        DFIR & Crowdstrike & Crowdstrike 2024 Threat Hunting Report & Jul 1, 2023 -- Jun 30, 2024 & TH & US
            & \emptycirc & \halfcirc & \emptycirc 
            & \fullcirc \\
        DFIR & CyberCX & 2025 Threat Report: Digital Forensics and Incident Response & 2024 & IR & AU 
            & \emptycirc & \fullcirc & \halfcirc 
            & \fullcirc \\ 
        DFIR & eSentire & 2024 Year in Review \& 2025 Threat Landscape Outlook & 2024 & TH linked with SOC and MDR & CA 
            & \emptycirc & \fullcirc & \halfcirc 
            & \emptycirc \\ 
        DFIR & Expel & Annual Threat Report 2025 & 2024 & SOC & US 
            & \emptycirc & \halfcirc & \emptycirc 
            & \fullcirc \\ 
        DFIR & Google Mandiant & M-Trends 2025 Report & Jan 1, 2024 -- Dec 31, 2024 & IR & US 
            & \halfcirc & \fullcirc & \emptycirc 
            & \halfcirc \\ 
        DFIR & IBM & IBM X-Force 2025 Threat Intelligence Index & 2024 & IR, TI & US 
            & \fullcirc & \fullcirc & \emptycirc 
            & \halfcirc \\ 
        DFIR & Palo Alto Networks & Global Incident Response Report 2025 & Oct 2023 -- Dec 2024 & Product telemetry, IR, TI & US 
            & \fullcirc & \emptycirc & \halfcirc 
            & \fullcirc \\ 
        DFIR & Rapid7 & 2024 Threat Landscape Statistics from Rapid7 Labs & Jan 1, 2024 -- Nov 30, 2024* & Product telemetry, IR in SOC, TI & US 
            & \emptycirc & \emptycirc & \emptycirc 
            & \emptycirc \\  
        DFIR & Secureworks & State of the Threat: A Year in Review 8th Edition, October 2024 & Jul 2023 -- Jun 2024 & Product telemetry, IR, TI & US 
            & \emptycirc & \emptycirc & \emptycirc 
            & \emptycirc \\ 
        DFIR & Sophos & It takes two: The 2025 Sophos Active Adversary Report & 2024 & IR, MDR critical cases & UK 
            & \halfcirc & \fullcirc & \fullcirc 
            & \fullcirc \\ 
        DFIR & TrendMicro & Trend 2025 Cyber Risk Report & Feb 2024 -- Dec 2024** & Product telemetry, TI & JP 
            & \fullcirc & \halfcirc & \halfcirc 
            & \emptycirc \\ 
        Carrier & At-Bay & The 2025 InsurSec Report: All Claims Edition & 2024 & Underwriting, Claims, TI & US 
            & \emptycirc & \fullcirc & \emptycirc 
            & \fullcirc \\ 
        Carrier & Coalition & Cyber Threat Index 2025 & 2024 & DF, Scans, Claims & US 
            & \emptycirc & \emptycirc & \emptycirc 
            & \emptycirc \\ 
        Carrier & Coalition & 2025 Cyber Claims Report & 2024 & Claims & US 
            & \halfcirc & \halfcirc & \emptycirc 
            & \fullcirc \\
        Aggregator & Cyentia & Information Risk Insights Study: It’s About Time & 2008 -- 2024*** & Public records (e.g., disclosures, legal filings, FOIA) & US 
            & \emptycirc & \halfcirc & \halfcirc
            & \fullcirc \\ 
        Aggregator & Verizon & 2025 Data Breach Investigations Report & Nov 1, 2023 - Oct 31, 2024 & DFIRs, LE, Cyberinsurers & US 
            & \fullcirc & \fullcirc & \fullcirc 
            & \fullcirc \\ 
        \bottomrule
    \end{tabularx}
    \caption{List of analyzed industry reports and their disclosed data: 
    geographic and sector breakdowns, sample size, scope of attacks analyzed.  
    Unless otherwise specified, \fullcirc \,= quantitative breakdown, \halfcirc \,= non-quantitative list only, \emptycirc \,= no list. \\
    * Except analysis of data leak sites which ran through 12/10/24. \\ 
    ** Except regional and sector breakdowns which cover July--December 2024. \\ 
    *** Ubiquitous yearly breakdowns make this report serviceable for comparison to 2024 data despite multi-year scope. \\ 
    $^\dagger$ IR = incident response; TI = threat intelligence; TH = threat hunting; SOC = (managed) security operations center; MDR = managed detection and response; DF = digital forensics; FOIA = Freedom of Information Act; LE = law enforcement. \\ 
    $^{\ddagger}$ Sophos: top few quantified, most just listed. At-Bay: frequencies indexed to an ill-defined reference point. Coalition: not sector composition of data, but percentage of customers per sector who file a claim. \\
    $^{\dagger\dagger}$ Sample size disclosure. \fullcirc \,= sample size of organizations provided; \halfcirc \,= lower bound inferrable; \emptycirc \,= no sample size. \\ 
    $^{\ddagger\ddagger}$ Composition of incidents included in analysis. \fullcirc \,= composition quantified; \halfcirc \,= scope inferrable but no breakdown, or incomplete ad hoc quantification; \emptycirc \,= scope unclear. Sophos: presented quantitatively in graph but exact numbers not provided. At-Bay: frequencies indexed to a reference point. \\
    }
    \label{tab:reports}
\end{table*}


\section{Reconciling IAVs with TTPs}
\label{app:iav-ttp-diffs}

Here, we provide further comparison of top IAVs and top TTPs from the same report (Section~\ref{subsec:comparing_top_iavs}, Table~\ref{tab:iav-vs-ttp}). In neither case can we fully reconcile differing numbers.

\paragraph{Palo Alto Networks}
It is unclear how T1048 Valid Accounts totals 41\% of cases. Phishing is listed separately, and the IAVs for \qquote{PAN}{previously compromised credentials}, \qquote{PAN}{brute force}, and \qquote{PAN}{IAM misconfigurations} sum to 33\%. 
The 8\% gap might be closed by \qquote{PAN}{other social engineering}, but as defined in PAN's report, not all attacks in this category (which include \qquote{PAN}{SEO poisoning, malvertising, smishing, MFA bombing and compromising the help desk}) necessarily target account access.

\paragraph{Mandiant}
We note that T1133 External Remote Services (22.4\%)---not in their own IAV schema---might be broken into exploitation and non-exploit account access. If this split were roughly even, we might add the former to T1190 Exploit Public-Facing Application (22.2\%) to match the IAV for Exploit (33\%), and the latter to T1078 Valid Accounts (20.8\%) to total 32\% account access. Since phishing is listed separately in both schemas, it is then unclear how this 32\% corresponds to top IAVs, as \qquote{Mandiant}{stolen credentials} and \qquote{Mandiant}{brute force} sum to just 23\% of cases. 
The remaining gap could be closed if other IAVs such as \qquote{Mandiant}{prior compromise} partially count toward account access, but the report does not provide enough information for a complete explanation, nor for validating the hypothesized exploit/non-exploit split.

\begin{table*}[th!]
    \centering
    \footnotesize
    \setlength{\tabcolsep}{5pt}
    \begin{tabular*}{\textwidth}{@{\extracolsep{\fill}}@{\,\,}l@{\,\,}l@{\,\,}c@{\,\,}c@{\,\,\,\,}|c@{\,\,}c@{\,\,}c|c@{\,\,}c@{\,\,}c@{\,\,}c@{\,\,}c@{\,\,}c@{\,\,}c@{\,\,}c@{\,\,}c@{\,\,}c@{\,\,}c@{\,\,}c}
        \toprule
        & & & \multicolumn{1}{c}{} & \multicolumn{3}{c}{Init. Access} & & & & & & & & & & & & \\
        \cmidrule(lr){5-7}
        Company & Report Name & \rot{Recon.} & \rot{Resource Dev.} 
        & \rot{Ext. Fac. Serv.} & \rot{Phishing} & \rot{Valid Accounts}
        & \rot{Execution} & \rot{Persistence} & \rot{Priv. Escalation} & \rot{Defense Evasion}
        & \rot{Cred. Access} & \rot{Discovery} & \rot{Lat. Movement} & \rot{Collection}
        & \rot{Cmd. and Ctrl.} & \rot{Exfiltration} & \rot{Impact} & \rot{Other} \\
        \midrule
        ArcticWolf & ArcticWolf Threat Report 2025 & \fullcirc & \emptycirc & \fullcirc & \fullcirc &  \emptycirc  & \fullcirc & \emptycirc & \fullcirc & \emptycirc & \emptycirc & \fullcirc & \fullcirc & \emptycirc & \emptycirc & \fullcirc & \fullcirc & \fullcirc \\
        Check Point & The State of Cyber Security 2025 & \emptycirc & \emptycirc & \fullcirc & \fullcirc & \fullcirc & \emptycirc & \emptycirc & \fullcirc & \fullcirc & \fullcirc & \emptycirc & \fullcirc & \emptycirc & \emptycirc & \fullcirc & \fullcirc & \fullcirc \\ 
        Crowdstrike & Crowdstrike 2025 Global Threat Report & \emptycirc & \emptycirc & \fullcirc & \fullcirc & \fullcirc & \emptycirc & \fullcirc & \fullcirc & \fullcirc & \emptycirc & \emptycirc & \fullcirc & \emptycirc &  \emptycirc & \emptycirc  & \emptycirc & \fullcirc  \\
        Crowdstrike & Crowdstrike 2024 Threat Hunting Report & \emptycirc & \emptycirc  & \fullcirc & \emptycirc & \fullcirc & \emptycirc & \emptycirc  &  \emptycirc & \emptycirc  &  \fullcirc & \fullcirc & \fullcirc & \emptycirc & \fullcirc & \emptycirc & \fullcirc & \fullcirc \\
        CyberCX & 2025 Threat Report: Digital Forensics and Incident Response & \fullcirc & \emptycirc & \emptycirc & \fullcirc & \fullcirc & \fullcirc & \emptycirc & \emptycirc & \fullcirc & \emptycirc & \emptycirc & \emptycirc & \emptycirc & \emptycirc & \fullcirc & \fullcirc & \emptycirc \\
        eSentire & 2024 Year in Review \& 2025 Threat Landscape Outlook & \fullcirc  & \emptycirc & \fullcirc  &  \fullcirc  &  \fullcirc  &  \fullcirc & \emptycirc & \fullcirc  & \fullcirc  & \fullcirc  & \fullcirc  & \fullcirc  & \emptycirc & \fullcirc & \emptycirc & \fullcirc  & \fullcirc  \\ 
        Expel &Annual Threat Report 2025 & \emptycirc & \emptycirc & \fullcirc & \fullcirc & \fullcirc &  \fullcirc &  \fullcirc & \emptycirc & \emptycirc & \fullcirc & \emptycirc & \emptycirc & \emptycirc & \emptycirc & \emptycirc & \emptycirc & \emptycirc \\
        Mandiant & M-Trends 2025 Report & \fullcirc & \emptycirc & \fullcirc & \fullcirc & \fullcirc & \fullcirc  & \fullcirc  & \fullcirc  & \fullcirc  & \fullcirc  & \fullcirc  & \fullcirc  & \fullcirc  & \emptycirc & \fullcirc  & \fullcirc  & \fullcirc \\
        IBM & IBM X-Force 2025 Threat Intelligence Index & \fullcirc & \emptycirc & \emptycirc & \fullcirc & \fullcirc & \emptycirc & \emptycirc & \emptycirc & \emptycirc & \fullcirc & \emptycirc & \emptycirc & \fullcirc & \emptycirc & \fullcirc & \fullcirc & \fullcirc \\
        PAN & Global Incident Response Report 2025 & \emptycirc & \emptycirc & \fullcirc & \fullcirc & \fullcirc & \fullcirc & \emptycirc & \fullcirc & \fullcirc & \fullcirc & \fullcirc & \fullcirc & \emptycirc & \emptycirc & \fullcirc & \fullcirc & \fullcirc \\ 
        Rapid7 & 2024 Threat Landscape Statistics &  \emptycirc & \emptycirc & \fullcirc & \fullcirc & \fullcirc &  \emptycirc &  \emptycirc &  \emptycirc &  \emptycirc &  \emptycirc &  \emptycirc &  \emptycirc &  \emptycirc &  \emptycirc &  \emptycirc &  \emptycirc &  \emptycirc \\ 
        Secureworks & State of the Threat: A Year in Review 8th Ed. & \emptycirc & \emptycirc & \fullcirc & \fullcirc & \fullcirc & \emptycirc & \emptycirc & \fullcirc & \emptycirc & \fullcirc & \fullcirc & \emptycirc & \emptycirc & \emptycirc & \emptycirc & \fullcirc & \emptycirc \\ 
        Sophos & It takes two: The 2025 Sophos Active Adversary Report & \emptycirc & \emptycirc & \fullcirc & \fullcirc & \fullcirc & \emptycirc & \emptycirc & \emptycirc & \emptycirc & \emptycirc & \emptycirc & \emptycirc & \emptycirc & \emptycirc & \emptycirc & \emptycirc & \emptycirc \\ 
        Verizon & 2025 Data Breach Investigations Report & \emptycirc & \emptycirc & \fullcirc & \fullcirc & \fullcirc & \fullcirc & \emptycirc & \fullcirc & \emptycirc & \fullcirc & \emptycirc & \fullcirc & \fullcirc & \fullcirc & \fullcirc & \fullcirc & \fullcirc \\
        At-Bay & The 2025 InsurSec Report: All Claims Edition & \emptycirc & \emptycirc & \emptycirc & \fullcirc & \fullcirc & \fullcirc & \emptycirc & \emptycirc & \emptycirc & \emptycirc & \emptycirc & \emptycirc & \fullcirc & \emptycirc & \fullcirc & \emptycirc & \emptycirc \\
        Coalition & Cyber Threat Index 2025 & \emptycirc & \emptycirc & \fullcirc & \fullcirc & \emptycirc & \fullcirc & \emptycirc & \emptycirc & \emptycirc & \emptycirc & \fullcirc & \emptycirc & \emptycirc & \emptycirc & \emptycirc & \emptycirc & \emptycirc  \\
        Cyentia & Information Risk Insights Study: It’s About Time  & \emptycirc & \emptycirc & \emptycirc & \emptycirc & \emptycirc & \emptycirc & \emptycirc & \emptycirc & \emptycirc & \emptycirc & \emptycirc & \emptycirc & \emptycirc & \emptycirc & \emptycirc & \emptycirc & \emptycirc \\
        \midrule
        \# Companies & Total & 5 & 0 
            & 13 & 15 & 15 
            & 9 & 3 & 8 & 6 
            & 9 & 7 & 8 & 4 
            & 3 & 8 & 10 & 9 \\
        \bottomrule
    \end{tabular*}
    \caption{MITRE ATT\&CK tactics that reports' recommendations are meant to mitigate. Although initial access is the most common attack phase addressed, recommendations also cover a wide range of other tactics.}
    \label{tab:attack-techniques}
\end{table*}


\section{Phishing and Email Attacks}
\label{app:iav-phishing}

Most reports discuss either phishing (attack tactic) (8/16 in 2024) or attacks conducted by email (infrastructure used) (7/16), but rarely both (3/16). Reports estimate their use as an IAV at a median 19.5\% and 28\% of incidents, respectively, ranging from 2.66\% (Sophos) to 68\% (Check Point).

Clearly, these two scopings have significant overlap---but not complete overlap. To assess the likely size of the overlap, we turn to the few reports that touch both or clarify scoping. Mandiant classifies email phishing and voice phishing separately, and reports 39\% and 6\% of cloud incidents due to each respectively (no voice phishing number is given for incidents broadly). Palo Alto Networks reports 23\% of incidents used phishing for initial access, while 28\% used email as a \qquote{PAN}{front of attack}. eSentire specifies that email malware comprises 7.2\% of incidents. Verizon DBIR is more difficult to interpret; it distinguishes phishing as an \qquote{Verizon}{Action variety} (16\%), email as an \qquote{Verizon}{Action vector} (27\%), and mail servers as an \qquote{Verizon}{Asset variety} (38\%), with the latter two values not specific to initial access. We tentatively conclude that attacks classified in one but not the other category factor into roughly single-digit percentages of incidents.

As with other IAVs, the composition of incident types may partially explain variance in the data. Most sources do not provide this breakdown; however, ArcticWolf and At-Bay both report that phishing or email-based attacks constitute 6\% or less of ransomware cases, but over 70\% of BEC and financial fraud cases.
While the data is too sparse to be definitive, we see some other corroborating signals. 
For instance, Sophos estimates phishing at a low 2.66\% of all incidents, and handles a negligible amount of BEC cases compared to ransomware and breaches (each about 40\%); IBM attributes a much higher 25\% of incidents to phishing, and reports that only 11\% of its cases are ransomware incidents.
Yet, some variance remains unexplained: IRIS reports both high prevalence of phishing (28\% of cases) and high prevalence of ransomware (nearly 40\%).


\section{Mapping Mitigations to Tactics}
\label{app:mitigations}

Despite nearly all reports suggesting defenses, it is not always clear which defenses are suggested to address which adversary tactics. Some linkages are expressed explicitly in the text; some are clear from the document structure (e.g., a block of text within a subsection about phishing); while for others, only the defensive measure itself is described. 
The vast majority of reports use an ad hoc mix of these communication strategies. Thus, we design our analysis to accommodate all three.

Where the logical linkage between a defensive mitigation and an adversary tactic is not clear, neither from the text itself nor from the document structure, we rely on the common wisdom of the security community---for instance, that MFA prevents phishing---to \textit{infer} the linkage. To do so systematically, we use MITRE's knowledge base which maps a library of mitigations (e.g., M1017 User Training) to the tactics it primarily protects against (e.g., T1566 Phishing).\footnote{Where a broad defensive measure (such as logging) address multiple tactics, we generously map it to all applicable tactics. We maintain an ``Other'' classification for the long tail of mitigations not in MITRE's knowledge base, such as high-level strategic or administrative guidance.} Despite the challenges of the MITRE ATT\&CK schema, this provides the firmest available foundation for our analysis. For consistency, we also translate to MITRE language even in cases where the logical linkage in the document is clear.

Finally, we qualitatively analyze the types of defenses recommended for each of the adversary techniques that reports most commonly suggest defenses for. One researcher applied inductive in-vivo coding to reports' mitigations text. Due to MITRE classification challenges similar to those we observed when analyzing bespoke IAV schemas (Section~\ref{sec:iavs}), we analyzed Exploit Public-Facing Application (T1190) and External Remote Services (T1133) together.


\section{Attack Phases of Reports' Suggested Defenses}

Table~\ref{tab:attack-techniques} shows the MITRE ATT\&CK tactics that each report recommends defenses to address.

\end{document}